\documentclass{aastex701}
\usepackage{hyperref}

\begin{document}

\title{Statistical Analysis of Solar Wind Density Enhancements in Parker Solar Probe/WISPR-I Observations Using Machine Learning}

\author[orcid=0009-0001-6261-4206]{Greta M. Cappello}
\affiliation{NASA Goddard Space Flight Center, 8800 Greenbelt Rd, Greenbelt, MD 20771, USA}
\affiliation{Institute of Physics, University of Graz, Austria}
\email[show]{greta.cappello@nasa.gov}  

\author[orcid=0000-0003-4867-7558]{Manuela Temmer}
\affiliation{Institute of Physics, University of Graz, Austria}
\email{manuela.temmer@uni-graz.at}  

\author[orcid=0000-0002-9309-2981]{Robert Jarolim}
\affiliation{High Altitude Observatory, NSF National Center for Atmospheric Research, 3080 Center Green Dr, Boulder, USA}
\email{rjarolim@ucar.edu}

\author[orcid=0000-0002-5068-4637]{Paulett C. Liewer}
\affiliation{NASA Jet Propulsion Laboratory, California Institute of Technology, Pasadena, CA, USA}
\email{paulett.c.liewer@jpl.nasa.gov}

\author[orcid=0000-0003-1485-9564]{Carlos R. Braga}
\affiliation{Johns Hopkins University Applied Physics Laboratory, Laurel, MD, USA}
\email{Carlos.Braga@jhuapl.edu}

\author[orcid=0000-0003-1692-1704]{Nicholeen Viall}
\affiliation{NASA Goddard Space Flight Center, 8800 Greenbelt Rd, Greenbelt, MD 20771, USA}
\email{nicholeen.m.viall@nasa.gov}

\author[orcid=0000-0001-7489-5968]{Volker Bothmer$\dagger$} 
\affiliation{Institut für Astrophysik und Geophysik, Georg-August-Universität, Göttingen, Germany}
\email{volker.bothmer@uni-goettingen.de}

\author[orcid=0009-0006-5022-9964]{Yuncong Li}
\affiliation{University of Science and Technology of China, Hefei, China}
\email{yuncongli@mail.ustc.edu.cn}
 
\begin{abstract}

Using white-light observations from the inner Wide-field Imager for Parker Solar Probe (PSP/WISPR-I), we present {a statistical study of} compact coronal density enhancements (DEs) and their solar-cycle variability. {Combining a supervised deep-learning detector with a tracking algorithm and retaining only DEs tracked for at least two hours, we identified 3,173 DEs in 28,724 images from encounters E01--E25. The pipeline reaches a precision of 0.77, favoring reliable structures.}

{The DE occurrence rate increases by an order of magnitude from solar minimum to maximum and, at the same PSP distance, is $\sim$2--3 times higher at intermediate--high than at low activity, with substantial encounter-to-encounter variability. Beyond $\sim$25--30~$R_\odot$, the rate scales as $r^{-\alpha}$ with PSP distance ($\alpha \approx 2.2$--$2.7$) and flattens closer in, likely an observational effect. Extrapolating the rate to 1~AU gives $\sim$2--7~DEs~day$^{-1}$, consistent with LASCO.} {The DEs have projected radial sizes from hundreds to $\sim$3000~Mm and a median speed of $229^{+102}_{-89}$~km~s$^{-1}$, with faster DEs ($>$400~km~s$^{-1}$) at higher activity. Their latitudinal distribution follows the heliospheric current sheet (HCS), broadening as the cycle progresses. DE detections drop during CME passages, likely due to obscuration and local disruption of the streamer and HCS, and recover 6--36~h later, possibly through release from the post-CME current sheet and the reforming HCS.}

{These results suggest that DEs comprise different families of structures with distinct velocities, sizes, and origins. The catalog provides a systematic database for investigating DE variety, HCS dynamics, and structured solar-wind release.}

\end{abstract}


\section{Introduction} 

The in-situ measured solar wind is found to be permeated by a wide range of mesoscale structures, spanning spatial scales between 5-10,000 Mm at 1 AU and temporal scales from tens of minutes to several hours \citep{Viall2023}. These structures may originate in the solar corona or form "en route" through various physical mechanisms in the heliosphere \citep[e.g.,][]{Verscharen2019}. {Potential mechanisms include} plasma turbulence, kinetic micro-instabilities, {and } merging of preexisting features. {Interaction} within large-scale structures, such as coronal mass ejection (CMEs; \citealt{Gosling1997}) and stream interaction regions (SIRs; \citealt{Cranmer2019}), may either enhance turbulence processes or act as amplifiers through compression for preexisting mesoscale features created at the Sun. Among these structures, mesoscale {density enhacements (DEs)}, such as blobs and periodic density structures, are of particular importance, as these structures act as direct tracers of the solar wind. Modern observations suggest that streamer blobs and periodic density structures (PDSs) are not distinct phenomena but rather represent different ends of a universal size spectrum of compact outflowing density structures \citep[e.g.,][]{DeForest2018ApJ}. Indeed, high cadence imaging from PSP/WISPR has revealed that bigger DEs (such as blobs) can be the envelopes of smaller periodic structures {\citep[see,][]{Poirier2023}}. 

Similar mesoscale DEs have been {identified} in remote-sensing data \citep[][]{Sheeley1997,SheeleyRouillard2010,Viall2015, Cappello2024,Ascione2024}, in-situ measurements \citep[e.g.,][]{Viall2008, Remeshan2024, Palmerio2024}, and magnetohydrodynamic simulations \citep[e.g.,][]{Lynch2025} {providing complementary evidence for their occurrence throughout the heliosphere}.

Early coronagraph observations from the LASCO instruments \citep{Brueckner:1995} aboard the Solar and Heliospheric Observatory \citep[SOHO][]{Domingo:1995} identified quasi-continuous density inhomogeneities flowing outward along the streamer belt with an occurrence rate of $\sim$4 blobs per day during solar minimum times \citep{Sheeley1997,Wang1998}. These so-called streamer blobs are interpreted as small-scale plasma ejecta released from the {cusp} over the tip of helmet streamers or at the interface between open and closed magnetic field lines \citep{Wang1998,Antiochos2011}. Multi-viewpoint observations from STEREO further suggested that streamer blobs possess the helical structure of magnetic
flux ropes rather than representing simple density condensations \citep{Sheeley2009}. \cite{Reville2020ApJ} and \cite{Poirier2023} further attribute their formation to a tearing-mode instability at the HCS, which fragments the current sheet into a "myriad" of small-scale flux ropes, although tearing instabilities and compressive perturbations may also contribute \citep{Furth1963,Higginson2018}. 

Global magnetic-field models have further shown that the separatrix-web \citep[S-Web;][]{Antiochos2011}, formed by the complex connectivity between open and closed magnetic flux, provides a natural framework for the release of intermittent slow solar wind through interchange reconnection along the heliospheric current sheet and adjacent separatrix arcs. This picture is supported by magnetohydrodynamic simulations {and observations} demonstrating that interchange reconnection naturally produces streamer blobs and related mesoscale structures that can persist throughout the heliosphere {\citep{Higginson2018, Alzate2025ApJ, Wallace2025a}}. 

DEs are also frequently observed in the aftermath of CMEs. The eruption of a CME stretches and opens the coronal magnetic field, leading to the formation of large-scale current sheets in its wake (appearing like a ray in white light), where magnetic reconnection can occur \citep{Vrsnak2009}. Observational evidence supports this scenario, as these rays often exhibit bidirectional or outward-directed flows consistent with reconnection outflows. High-resolution observations using heliospheric image data from the Wide Field Imager for Parker Solar Probe \citep[WISPR;][]{Vourlidas2016} aboard Parker Solar Probe \citep[PSP;][]{Fox2016} have shown numerous kinds of DEs \citep{Howard2022}. Specifically, blob-like structures or plasmoids have been observed at the rear and along the flanks of CMEs, suggesting interaction processes between the CME flux rope and the ambient solar wind \citep[e.g.,][]{Cappello2024,Patel:2025,Vourlidas2025}. \cite{Liewer2024} and \cite{Liewer2025}, also analyzing WISPR images, found a nearly continuous flow of blobs in the HCS as seen in LASCO and STEREO. In addition, magnetic islands have been identified as signatures of magnetic reconnection, likely formed through tearing-mode instability, in which reconnection occurs at multiple X-points, giving rise to magnetic structures between them \citep[e.g.,][]{Ascione2024}. Finally, in-out pairs have also been reported as characteristic signatures of reconnection-driven plasma dynamics \citep[e.g.,][]{Vourlidas2025}.

A recent study focusing on blob-like DEs and their kinematics as observed from $\sim 1$~AU using coronagraph images from the Solar Terrestrial Relations Observatory \citep[STEREO;][]{Kaiser:2008} SECCHI/COR2 instrument \citep{Howard:2008}, derives a three-stage evolution involving reconnection-driven release, drag-type interaction with the solar wind, and eventual co-motion with the background solar wind \citep{LopezPortela2025}. From remote sensing image data taken at 1~AU, streamer blobs are found to attain radial sizes of up to $\sim$12 Rs for a distance of 30~Rs from the Sun \citep{Sanchez2017ApJ}. 
In contrast, in-situ  measured DEs at 1 AU appearing periodically are derived to be smaller with spatial scales between 70 to 3000 Mm, i.e., 0.1--4~Rs \citep{Viall2015}. A major challenge in heliophysics remains establishing a direct link between DEs observed in remote-sensing white-light images and those measured in situ, owing to observational limitations and the complex evolution of solar wind structures.

In conclusion, observational results reveal that solar-wind density structuring exists over a broad range of temporal and spatial scales. As such structures propagate outward, they provide an important probe of solar wind formation and evolutionary processes. Moreover, they may introduce variability into the solar wind contributing to enhanced geoeffectiveness \citep[e.g.,][]{Kepko2019JGRA, Kurien2024JGRA}. 

This study focuses on an objective approach to statistically investigate DEs in white-light heliospheric image data. The rapidly varying observing geometry of PSP provides unprecedented access to the near-Sun heliosphere, enabling the continuous tracking of {DEs} shortly after their release from the corona and before they undergo substantial evolution. For that we use data from the WISPR-I (inner WISPR) instrument covering encounters 1--25 (E1--E25). The large number of images reveal dense populations of DEs, making manual identification and tracking impractical. To address this, we developed a supervised deep learning model for automated DE detection, enabling a systematic statistical analysis of blob occurrence, locations, and evolution in the near-Sun environment up to approximately 40 solar radii. Investigating the latitudinal origin of the DE variability provides insight into where intermittent magnetic reconnection occurs in the solar corona. Furthermore, by investigating the temporal occurrence of DEs, we explore how the corona and solar wind recover following major eruptive events, with the goal of constraining the timescales over which the outer corona returns to its pre-CME state.

The paper is organized as follows. In Section~\ref{sec:data}, we describe the data and methods used in this study, including the {supervised deep learning} framework for DEs detection. Data processing and the method are further described in detail in Appendices~\ref{app:data_products} and \ref{app:ML}. The results are presented in Section~\ref{sec:results}, where we characterize the spatial distribution, sizes, {kinematics of the DEs, their occurrence over time and dependence on the solar cycle, and the dependence of their occurrence rate on observing geometry and radial distance}. Appendix~\ref{app:statistics} provides detailed statistics for every encounter. Finally, Section~\ref{sec:discussion} discusses and gives the main conclusions {and outlooks} of this work.

\section{Data and Method}\label{sec:data}
\begin{figure*}[ht!]
\centering
\includegraphics[width=\textwidth]{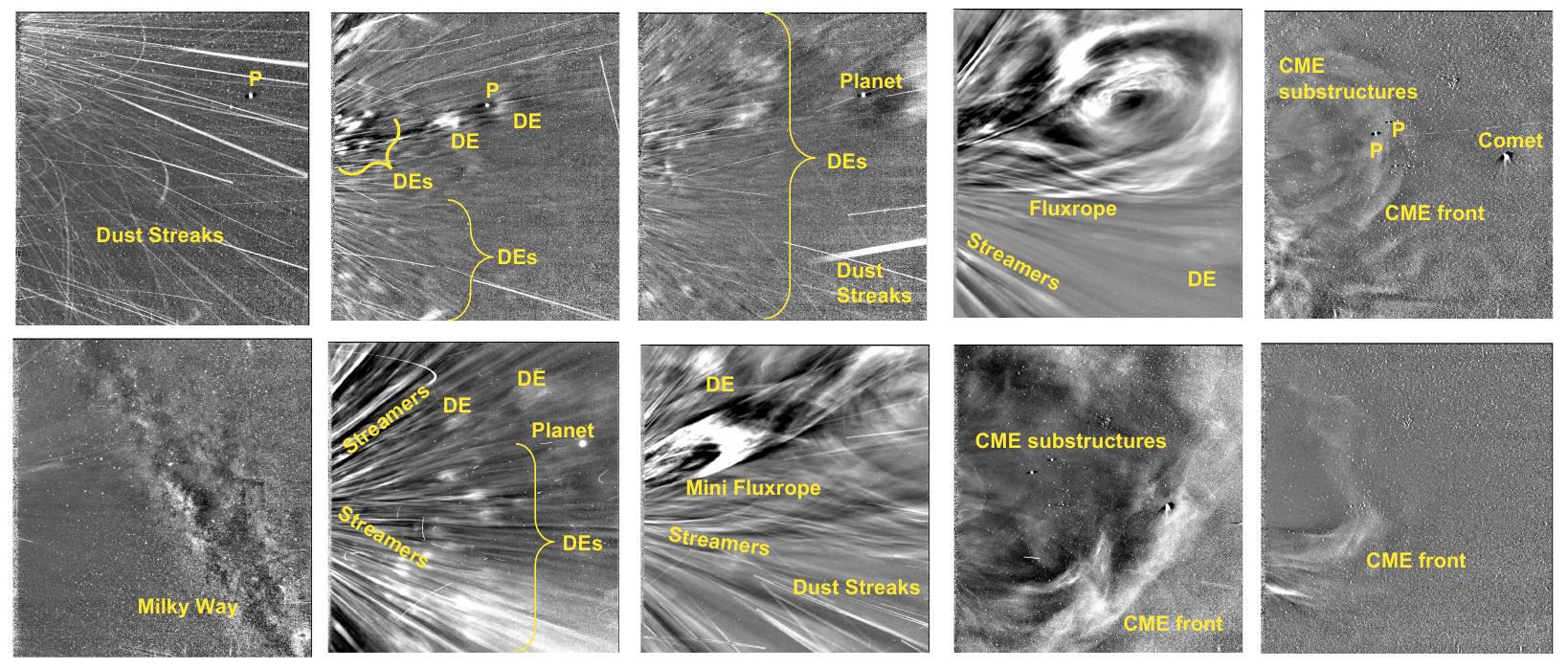}
\caption{Representative examples of structures observed in LW WISPR-I images. The panels illustrate the diversity of features imaged by WISPR, including dust streaks produced by dust impacts on the detector, DEs (also referred to as blobs), planets (P), a comet, background stellar emission from the Milky Way, CME fronts, CME substructures, and flux-rope-like structures. The DEs appear as localized brightness enhancements embedded within the solar wind and are often embedded in streamers or in the current sheet in the wake of CMEs.}
\label{fig1}
\end{figure*}
WISPR is made of two telescopes, WISPR-I and WISPR-O. Together, they image the solar corona over a wide range of elongations, from approximately 13.5$^\circ$ to 108$^\circ$, with a transverse FoV of about 40$^\circ$. Both instruments observe white-light emission in the visible wavelength range over $\sim$470--800 nm \citep{Vourlidas2016, Hess2021}. Here we use only data from WISPR-I.

The WISPR team has developed several data products designed to emphasize different coronal features depending on the scientific objective. In this study we use LW-data, processed by a method to enhance density structures by increasing the contrast of faint dynamic features through short-timescale background estimation, thereby facilitating their detection and tracking \citep{Howard2022}. More details on the various data products from WISPR are given in the Appendix~\ref{app:data_products}. 

To set up the machine learning algorithm, we construct a comprehensive labeled dataset across multiple PSP encounters, spanning a wide range of heliocentric distances and observational conditions. Approximately 25--30 frames were manually selected {in each} encounter to ensure diversity and to avoid the inclusion of sequential or highly similar frames. The {final} dataset consists of {a total of} 683 LW-processed WISPR images and captures a wide variety of features within the WISPR field of view (FoV), including CMEs, streamer blobs, post-CME current-sheet blobs, magnetic islands, and other small-scale {DEs}, as well as dust streaks, planets, and the Milky Way. Representative examples are shown in Figure~\ref{fig1}. 

{Using the publicly available Label Studio tool\footnote{\url{https://labelstud.io/}}, a total of 2,475 DEs were manually annotated with oriented bounding boxes (OBBs). Only compact brightness enhancements that could be clearly distinguished from the surrounding coronal structures were selected, while ambiguous features, instrumental artifacts, and enhancements too faint or diffuse to be delineated reliably were excluded. These annotations were used to train and evaluate the model. In an independent test, two observers separately annotated a subset of these WISPR-I frames. The DEs identified per frame by the two observers are only moderately correlated ($r \approx 0.6$), showing that DE identification is inherently subjective even for experienced observers.} 

\subsection{Machine learning framework and results} \label{sec:ml}
For the automatic detection of bounding boxes, we build on Ultralytics YOLO (You Only Look Once) deep-learning object-detection framework. YOLO-based models have been increasingly applied to the automated detection and localization of features in solar and heliospheric imaging data (e.g., \citealt{Diercke2024,2025SoPh..300...89S,2026JGRH....301023G,2026ApJS..285...18L}). Ultralytics provides several object detection models pre-trained on images of everyday objects. {Here, we adopt a transfer learning approach \citep{pan2010transfer}, using the pre-trained weights to initialize the model and then fine-tuning it on our manually labeled DE dataset. This allows the model to adapt previously learned visual features to the target task and can improve detection performance and accelerate convergence.}

{For our task, we adopted the small YOLO11 oriented-bounding-box model} (YOLO11s-OBB\footnote{\url{https://github.com/ultralytics/ultralytics}}), {pretrained and then fine-tuned} to detect a single class, DEs. Oriented boxes suit DEs, which often appear elongated and tilted in WISPR-I images. {To avoid overfitting (e.g., learning features specific to the training images including noise) we have adopted the small variant.} The main training steps are summarized below, with details in Appendix~\ref{app:ML}.

\begin{figure}
    \centering
    \includegraphics[width=0.8\linewidth]{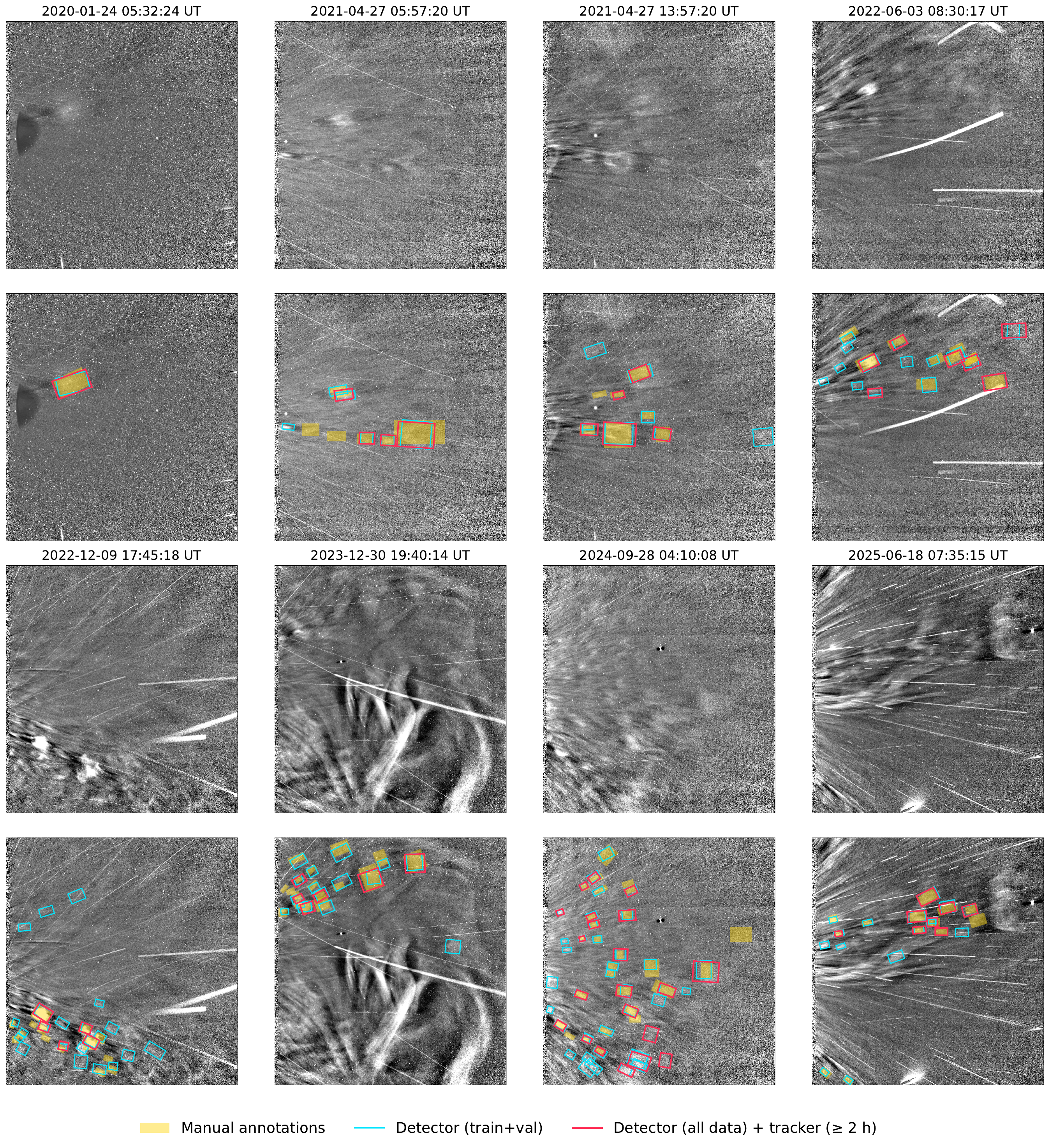}
    \caption{{Eight example LW WISPR-I images (first and third rows), shown again in the second and fourth rows with the manual annotations (yellow shading), the single-frame detections of the detector trained on the training and validation sets (cyan boxes), and the detections of the final pipeline, retrained on all labeled data and retaining only DEs tracked for $\geq$2~h (magenta boxes).}}
    \label{fig:fig2_comparison}
\end{figure}

{For each encounter, the selected frames of the dataset were ordered in time and divided into contiguous blocks: a test block (20\%), two validation blocks (10\% in total) placed immediately before and after the test block, and the remaining frames for training (70\%). The validation blocks act as buffers that separate the test frames from the training frames in time. To avoid testing always on the same orbital phase, the position of the test block was varied between encounters, covering five phases (early, early-middle, perihelion, late-middle, and late), each used in five encounters.} This strategy ensured balanced coverage of the encounter evolution and avoided a systematic bias toward perihelion observations.

{The model settings were tuned using the validation set. Training was run for up to 150 passes through the training images (epochs) and stopped early if the validation performance did not improve for 30 consecutive passes. The final model was then retrained on the combined training and validation sets for the resulting 91 epochs and evaluated on the test set.} After detecting DEs in {single} WISPR-I {frames with the trained single-frame detector}, {we link them} in consecutive frames using the ByteTrack algorithm implemented in YOLO\footnote{\url{https://docs.ultralytics.com/it/modes/track}}. {Indeed, temporal coherence is introduced only after detection.} The tracking algorithm assigns a persistent ID to detections that are spatially and temporally consistent from one image to the next, allowing each DE to be followed over time. We then compute the duration of each track from its first to last detection and retain only structures tracked for at least 2 hours.

{We evaluate the detections with two standard metrics. The precision measures how reliable the detections are: of all the objects the model identifies as DEs, it is the fraction that correspond to a manually annotated DE. The recall measures how complete the detections are: of all the manually annotated DEs, it is the fraction that the model finds. On the test set, the detector alone attains a recall of 0.71 and a precision of 0.49; that is, it recovers most annotated DEs, but approximately half of its detections have no annotated counterpart. Including the tracking step suppresses most of these spurious detections and increases the precision to 0.77, while the recall decreases to 0.35 because DEs that cannot be tracked for at least 2 hours are discarded. These values should be regarded as conservative. Several unmatched detections were found to correspond to plausible DEs absent from the manual annotations, whereas most missed DEs are faint structures that are difficult to identify even by visual inspection. Moreover, since the annotations were performed on single frames, some annotated features may not persist in time and are therefore discarded by the tracking step. Given the difficulty of the task, the human-labeled dataset is not an exact census of DEs. Further details on the training procedure and the evaluation on the test set are provided in Appendix~\ref{app:ML}.}

{After the evaluation on the test set,} we retrained the {detector} for 91 epochs on the complete labeled dataset, including the training, validation, and test sets, to maximize the information available to the final model. {Combined with the tracking step, this model was applied} to all 28,724 available LW WISPR-I images from E1 to E25 (no LW data are available for E3)\footnote{\url{https://wispr.nrl.navy.mil/data/rel/fits/LW/}} to build the DE catalog. {The supplementary detection videos\footnote{{Link to ApJ additional materials.}} show that the final pipeline performs well, reliably identifying DEs and following them as they propagate through the WISPR-I field of view. Although it does not recover every DE, the pipeline provides a large, consistently selected sample suitable for a systematic statistical analysis of DE occurrence, location, and evolution near the Sun. Additionally, a GitHub repository\footnote{\url{https://github.com/gretacappello/Blob_detection/tree/main}} provides example notebooks, usage instructions, and the trained detection only model.}

{Figure~\ref{fig:fig2_comparison} compares, for eight example images, the manual annotations with the detections of the detector alone and of the final pipeline used to build the DE catalog. Most detections of the final pipeline coincide with annotated DEs. Many single-frame detections without a manual counterpart, such as those in the upper part of the 2022 December 9 image, are not retained after tracking, showing that the tracking step efficiently removes spurious detections. Conversely, some faint annotated DEs are not recovered (e.g., in the 2021 April 27 and 2024 September 28 images), while the pipeline also identifies a few structures that were not annotated but resemble genuine DEs (e.g., 2024 September 28), consistent with the incompleteness of the manual annotations.}

\section{Results}\label{sec:results}

We trained a YOLOv11 OBB model to automatically detect DEs in LW-processed WISPR-I images from PSP encounters E1 through E25. The detection algorithm is paired with the ByteTrack tracking algorithm to associate detections across consecutive images and identify DEs that persist for at least two hours. Given the complexity and inherent subjectivity of identifying faint {DEs, the final pipeline} showed {a precision of about 77\%. More details are provided in Section \ref{sec:ml} and Appendix~\ref{app:ML}.}

We applied our trained YOLO model to 28,724 LW WISPR images from E1 to E25, initially detecting a total of 230,324 non-unique DEs using a confidence threshold of 0.1. This low threshold was chosen to capture faint features at the edge of the FoV, which are essential for maintaining temporal continuity in optical-flow tracking. After filtering for consistent motion, only 70,052 individual detections of the 230,324 were linked into 3,173 unique DE tracks.

The resulting DE database forms the basis of the statistical analyses presented in this section. We first investigate the spatio-temporal distribution of DEs with respect to the heliospheric current sheet (Section~\ref{subsec:lat}), followed by an analysis of their morphology and kinematics (Section~\ref{subsec:kin}). {We then examine the temporal evolution of the DE occurrence rate and its relation to transient solar activity such as CMEs (Section~\ref{subsec:time}). Finally, we investigate how the occurrence rate depends on solar activity, on the observing geometry, including line-of-sight (LoS) integration effects, and on the radial distance of the DEs (Section~\ref{subsec:los}).}

{To make our findings transparent, reproducible, and available for others to use, we provide the detected blobs and their characteristics as a database\footnote{\dataset[DOI: 10.5281/zenodo.24020324]{https://doi.org/10.5281/zenodo.24020324}}. For each WISPR LW FITS file, the database provides the three-dimensional position of PSP, the derived location of the DEs (longitude, latitude, and the heliocentric distance) in both heliographic stonyhurst (HGS) and carrington coordinates, as well as their radial extent in Mm and IDs.}

\subsection{Latitudinal distribution over time}
\label{subsec:lat}

From the output of the YOLO detector paired with the optical-flow tracker, we extract the pixel coordinates of the center of the OBB of each detected DE. {For each center pixel, we compute the elongation $\varepsilon$ and the out-of-plane angle $\beta$, measured from the Sun--PSP line within and out of the PSP orbital plane, respectively \citep[][see Fig.~2 therein and Appendix~A for the full mathematical derivation]{Cappello2026}. The scattering angle $\chi$ is the angle between the observer's LoS and the radial vector from the Sun to the scattering electron. Along any LoS, the Thomson-scattered emission is maximized at $\chi = 90^\circ$. The locus of these points is the Thomson surface (TS), a sphere whose diameter is the Sun--observer line \citep{Vourlidas2006}. Assuming that bright white-light features lie close to the TS, we obtain the heliocentric distance $r_2$, latitude $\delta_2$, and longitude $\gamma$ of each DE in the PSP frame\footnote{With the central angle $\varepsilon'$, the PSP heliocentric distance $r_1$, $\chi'$ the scattering angle and $\gamma'$ the angle at the Sun in the Sun--$P'$--PSP triangle, the general relations are $r_2 = r_1\sin\varepsilon'/\sin\chi'$, $\sin\delta_2 = \sin\gamma'\sin\beta/\sin\varepsilon'$, and $\sin\gamma = \sin\gamma'\cos\beta\cos\varepsilon/(\sin\varepsilon'\cos\delta_2)$. On the Thomson surface, $\chi' = 90^\circ$ and $\gamma' = 90^\circ - \varepsilon'$, so that $r_2 = r_1\sin\varepsilon'$ and $\sin\delta_2 = \sin\beta/\cos\beta\cos\varepsilon$.}, which are then converted to heliographic Stonyhurst (HGS) and Carrington coordinates.}

\begin{figure*}[ht!]
\centering
\includegraphics[width=\textwidth]{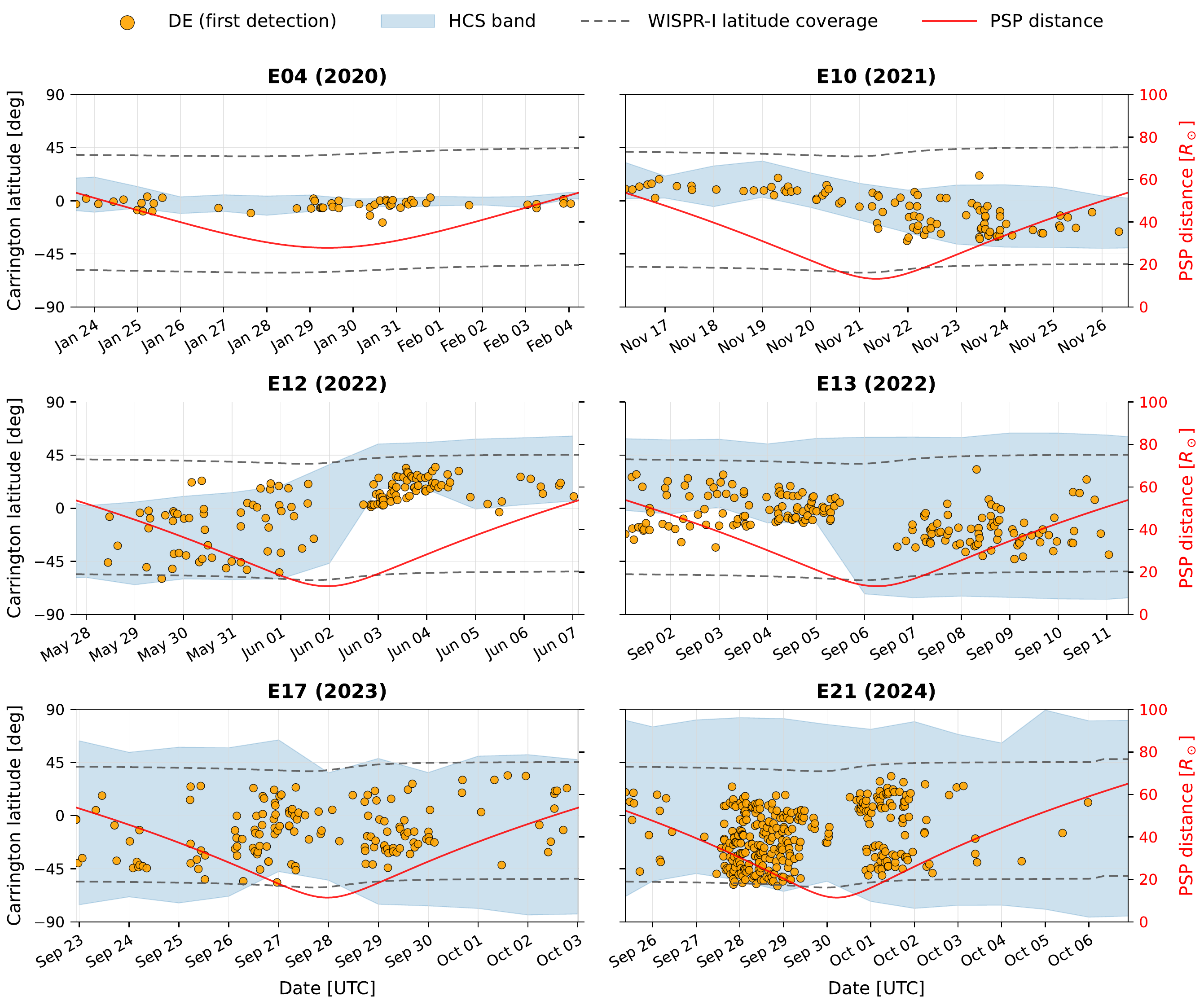}
\caption{Latitude of the blobs over time (in orange) for a selection of PSP encounters (E04, E10, E12, E13, E17, E21), under the assumption the blobs are all located at the TS. Each point represents an individual detection along a tracked DE trajectory; The azure shaded region represents the range of {carrington} latitudes spanned by the tilted HCS from the spacecraft location to {120° in longitude}, providing an estimate of the HCS latitudinal warping within the WISPR FoV. The HCS data are courtesy of the IRAP connectivity tool. {The black dashed lines show the latitude range covered by the WISPR-I FoV over time.}}
\label{fig_lat}
\end{figure*}

Figure \ref{fig_lat} shows the {latitudinal} distribution of the YOLO detected DEs in Carrington latitude during different PSP encounters as a function of time. Each panel corresponds to a single encounter, while the secondary y-axis (red curve) indicates the heliocentric distance of PSP. Several notable features emerge from this figure. First, the latitudinal distribution of DEs within the WISPR FoV varies significantly both within individual encounters and between encounters over time, likely reflecting the evolution of solar activity, from conditions near solar minimum during the early encounters to increased activity during the middle and later encounters. Second, a broader spread in latitude becomes more apparent in later encounters, consistent with the more complex large-scale coronal and heliospheric structures occurring during higher activity levels. See also Figure~\ref{fig:statistics} in Appendix~\ref{app:statistics} for plots from all encounters.

To examine the {relationship with }the HCS, we estimate the latitudinal extent of the tilted HCS within the WISPR FoV (azure shaded area in Figure~\ref{fig_lat}). For that we calculate the latitudinal coverage of the HCS over a 120° longitudinal sector extending from the longitude of the projected PSP position on the solar surface toward the west, using HCS maps from the IRAP Connectivity Tool\footnote{\url{https://connect-tool.irap.omp.eu/}}. As can be seen, the resulting latitudinal band of the HCS closely overlaps with the derived DE positions, providing further evidence that these DEs are associated with magnetic reconnection processes occurring along the HCS, i.e., streamer belt dynamics. Interestingly, a step-like variation is visible in several encounters (e.g., E10, E12, E13), where the dominant DE latitude strongly changes before and after perihelion, suggesting that WISPR samples different regions of the inner heliosphere as PSP moves along its orbit. Often during perihelia, the HCS is crossed or CMEs occur (see Figures~\ref{fig_statistic} and \ref{fig:statistics}), marking a change in the coronal structure that is observed in projection by WISPR-I. {Additionally, the black dashed lines show the latitude range covered by the WISPR-I FoV over time, obtained for each frame by projecting the top-left and bottom-left pixels onto the Thomson surface.}

\subsection{{Size and kinematics}}
\label{subsec:kin}
We estimated the projected radial {size of the DEs from the predicted OBBs}. The derived box extents were then converted into angular sizes using the local WCS information of the corresponding WISPR-I FITS image information and subsequently converted into projected physical sizes (Mm) using the estimated spacecraft–DE distance as derived from the PSP heliocentric distance, the estimated DE heliocentric distance, and the observed elongation {as shown in Section \ref{subsec:lat}}. This procedure provides, for every detected DE, an estimate of its {projected radial dimension in} the plane of the sky, enabling a statistical investigation of the characteristic size of DEs as a function of their heliocentric distance. 

\begin{figure}
    \centering    \includegraphics[width=1\linewidth]{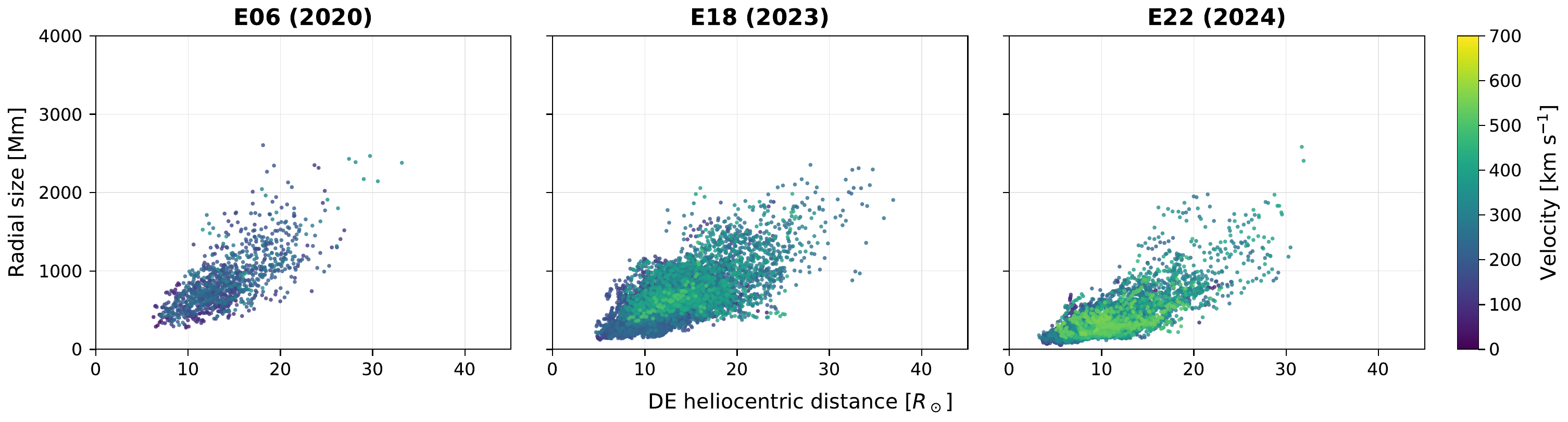}
    \caption{{Projected radial size of DEs as a function of heliocentric distance $r_2$ during E06 (left), E18 (middle), and E22 (right). Each point corresponds to an individual detection, color-coded by the radial velocity of its parent track (0--700~km~s$^{-1}$). Results for all encounters are shown in Appendix~\ref{app:statistics}.}}
    \label{fig:size_kin_ar}
\end{figure}

{Figure~\ref{fig:size_kin_ar}} shows the projected radial extend of detected DEs in Mm as a function of its distance to the Sun for selected encounters (E06, E18, E22). The derived characteristic sizes range from a few hundred Mm up to approximately 3000 Mm.  The selected encounters represent different phases of solar activity (see also Figure~\ref{fig:cycle}), namely, minimum, ascending (intermediate) and maximum, respectively. {In all three, the projected radial size increases with $r_2$, consistent with the expansion of DEs as they propagate outward, while the velocity distributions differ between encounters. During E06, we observe DEs from $r_2 \sim 7~R_\odot$ outward, predominantly slow ($\sim$100--250~km~s$^{-1}$). During E18, faster DEs ($\sim$300--450~km~s$^{-1}$) appear already at $r_2 \sim 10$--$20~R_\odot$. During E22, the fastest DEs ($\gtrsim$450~km~s$^{-1}$) are found at $r_2 \sim 5$--$18~R_\odot$. In later encounters, we observe DEs from closer to the Sun (from $r_2 \sim 3~R_\odot$ outward in E22) and with smaller sizes at a given distance, because PSP's closer perihelia bring the inner edge of the WISPR-I FoV nearer to the Sun and allow finer structures to be resolved. The distributions for all encounters are shown in Appendix~\ref{app:statistics}.}

By fitting the heliocentric distance of each unique DE over time we obtain a median velocity of {$229^{+102}_{-89}~\mathrm{km\,s^{-1}}$}, consistent with expected velocities for the slow solar wind dominated by plasma from sector-reversal-regions and the streamer belt \citep[e.g.,][]{Xu:2015}. This supports a close association between DEs and the streamer belt, consistent with their latitudinal distribution (Section~\ref{subsec:lat}). This finding is consistent with the observed latitudinal distribution and further supports the close association between DEs and the streamer belt.

\subsection{Blob occurrence over time}
\label{subsec:time}

To estimate the DE occurrence rate while avoiding multiple counts of the same structure in consecutive images, we retain only the first detection of each unique tracked DE within successive 4-hour time bins. The 4-hour interval was chosen because it approximately corresponds to the median lifetime of tracked DEs across PSP E1--E25, although some structures remain detectable for up to 15--20 hours. {In addition, since this analysis focuses on short-term variations in DE counts, a 4-hour bin provides adequate temporal resolution.} 

\begin{figure*}[ht!]
\centering
\includegraphics[scale = 0.70]{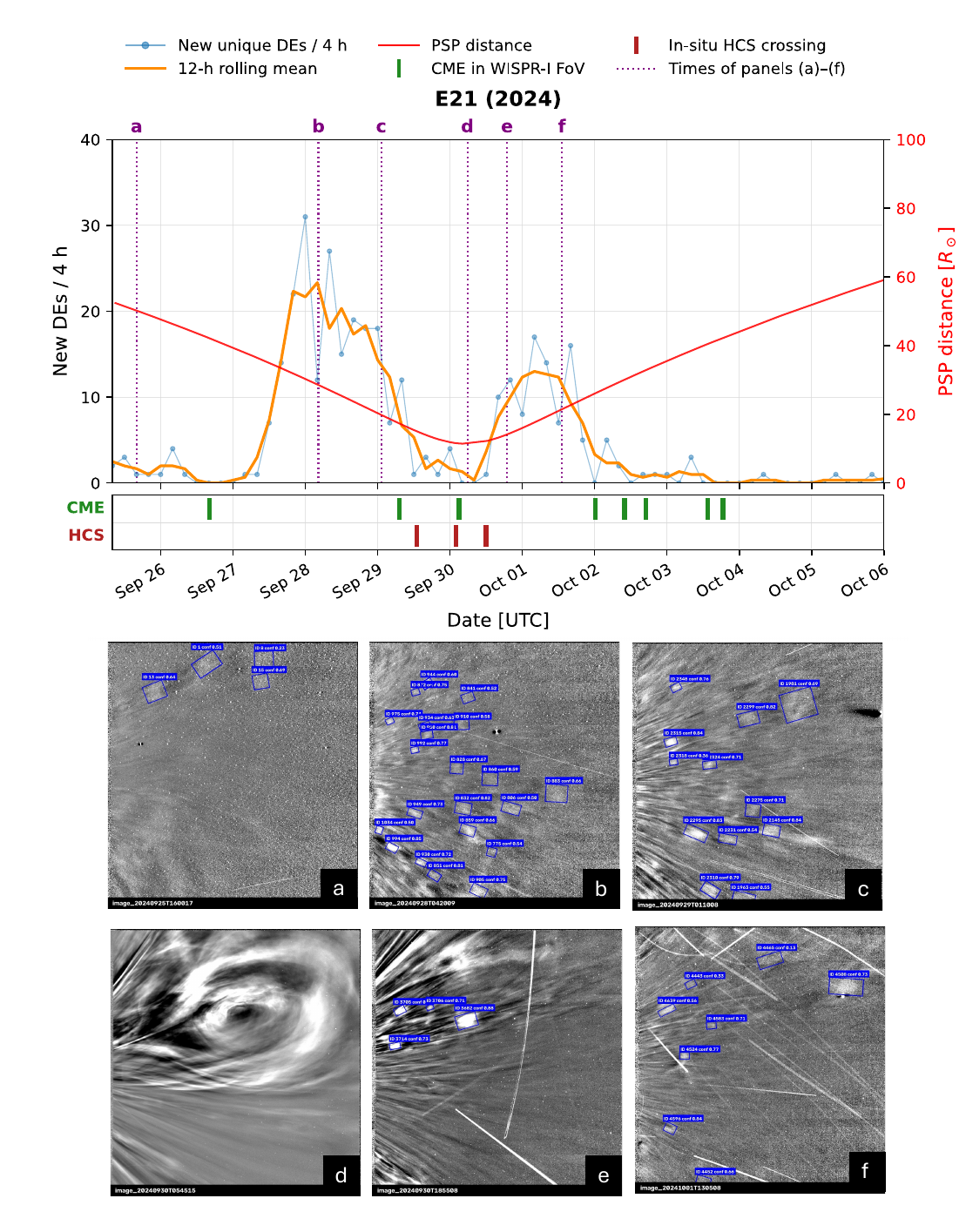}
\caption{Top: number of unique track IDs of blobs per 4-hour bins {(blue dots) and their 12-hours rolling mean (orange line)}. The red curve indicates the distance of PSP to the Sun in solar radii. The vertical green lines {in the time series} give times of CME occurrences within the FoV of WISPR, while the vertical {red lines} mark detections of the HCS crossing from in-situ measurements {from PSP}. Bottom: labeled WISPR-I images over E21 (a--f).}
\label{fig_statistic}
\end{figure*}

Figure \ref{fig_statistic} shows exemplary for E21 the time series of the unique DEs in 4-hour bins. We also mark the times of in-situ HCS PSP crossings, as well as CMEs events identified through visual inspection of the WISPR-I observations. In addition, six snapshots (a--f) of the WISPR FoV at selected times are included to illustrate the evolving coronal environment. From that we observe a clear increase in the number of DEs from 25 to 29 September 2024, most likely associated with the decreasing heliocentric distance of PSP, which enhances the visibility of faint structures as features appear brighter and more resolved. During this interval, DEs are distributed radially over a broad range of latitudes (Figure~\ref{fig_statistic} b). On 30 September 2024 at 04:50 UT, a CME enters the WISPR-I FoV and temporarily dominates the scene (Figure~\ref{fig_statistic} d). Approximately half a day later, a train of blobs becomes visible in the wake of the CME, aligned near the latitude of the CME central axis (Figure~\ref{fig_statistic} e). On 1 October, an enhanced DE population is still present in the same region of the FoV, although the number of detections decreases and the structures begin to spread toward lower latitudes (Figure~\ref{fig_statistic} f). In general, CMEs crossing the FoV can obscure DEs and reduce their detectability, artificially lowering the counts.

More generally, minima in the derived DE occurrence rates are frequently observed during times when CMEs occupy the FoV (see Figure~\ref{fig:fit_blobs} in Appendix~\ref{app:statistics}). {CMEs may temporarily disrupt the streamer and HCS where DEs form. The observed minima are therefore likely a combination of reduced detectability and a genuine, temporary depletion of DEs, followed by an enhanced DEs release as the current sheet reforms.} By identifying the local minimum within two hours after the CME appearance within the WISPR FoV, we measured the time required for the rate to return to pre-CME levels {by computing the time to the closest following maxima}. 

This "recovery times" range from 6 to 36 hours, varying based on whether the spacecraft observed the CME's core or its flank.  {In particular, we observe that the rise} in DE detections following the CME passage aligns with the CME's propagation path. This is indicative of the CME leaving behind a structurally modified medium, and a possible "en-route" formation of DEs as consequence of current sheet fragmentation \citep[see e.g.,][]{Mei:2017}. Recent findings show the dynamic relation between CMEs and HCS \citep[][]{Romeo:2023,Temmer:2026}, which is interesting to study in more detail using heliospheric image data. Figure~\ref{fig:fit_blobs} in Appendix~\ref{app:statistics} shows the temporal evolution of the number of unique DE tracks in 4-hour bins for encounters E1--E25.  

\subsection{{Dependence of DE occurrence on solar activity, observer distance, and radial distance}}
\label{subsec:los}

{To quantify how the DE occurrence rate depends on the solar activity, the heliocentric distance of the observer, and their radial distance, we define the quantity ``daily unique DEs'', i.e. the number of distinct tracked DEs detected each day. Unlike the 4-hour bins used above to study short-term variations (see Section \ref{subsec:time}). Additionally, since CMEs crossing the WISPR-I FoV can obscure DEs and produce artificial minima in the DE occurrence rate, we exclude all DE counts within $\pm3$\,hours of each CME. }

\begin{figure}
    \centering
    \includegraphics[width=\textwidth]{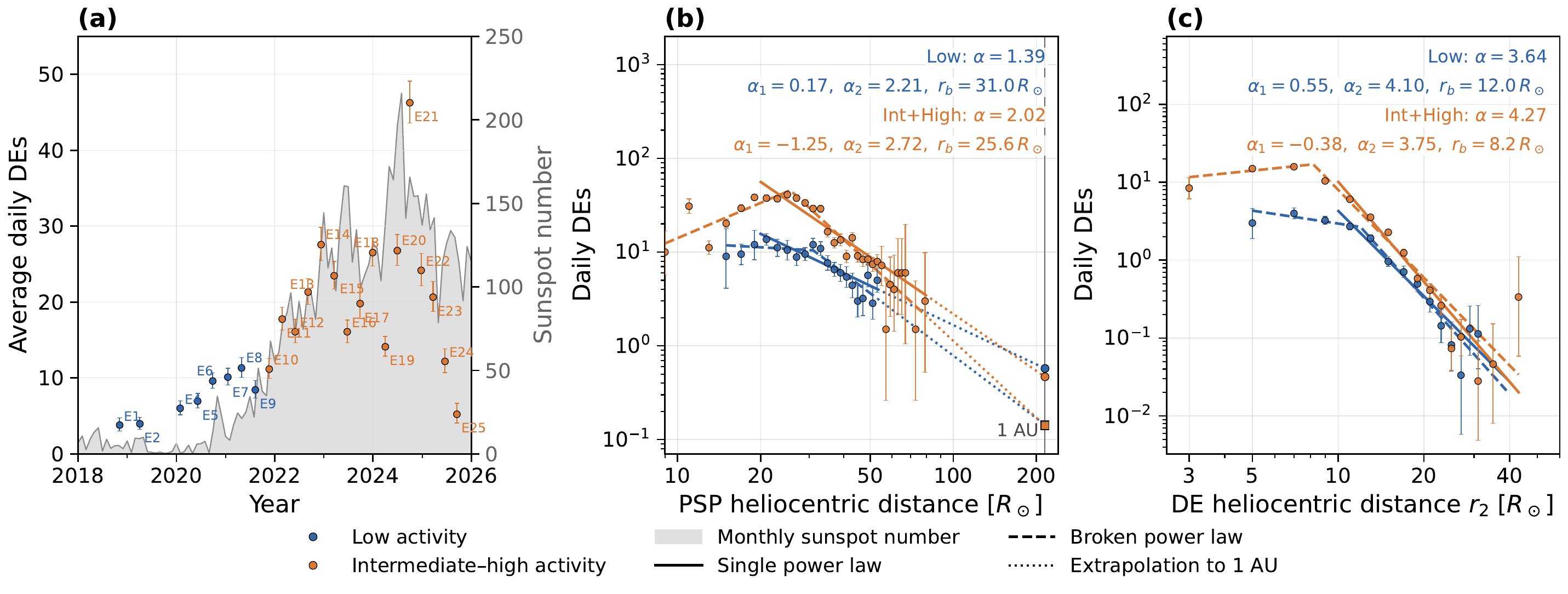}
    \caption{{Solar-cycle dependence of DE occurrence in WISPR-LW data. Panel a: average daily DEs across PSP encounters, overlaid with monthly sunspot numbers. {Colors indicate low (blue) and intermediate-to-high (orange) solar activity, and error bars show 95\% Poisson confidence intervals. Panel b and c: daily DEs occurrence rate as a function of the PSP heliocentric distance (b) and of the DE heliocentric distance $r_2$ (c), for low (E01--E09) and intermediate-to-high (E10--E25) solar activity, with single and broken power-law fits (solid and dashed curves, respectively). In panel b, dotted curves show the extrapolations to 1~AU.}}}
    \label{fig:cycle}
\end{figure}

{Panel a in Figure~\ref{fig:cycle} shows the average daily rate of unique DEs per encounter together with the monthly sunspot number \citep{SILSO_Sunspot_Number}. The rate broadly follows the solar cycle, increasing by roughly an order of magnitude from $\sim$4~DEs~day$^{-1}$ near solar minimum (2018) to $\sim$25--45~DEs~day$^{-1}$ near maximum (2023--2024). We classify encounters by their mean monthly sunspot number (SNN), using the 33rd percentile as the threshold: low activity (lowest 33\%, SSN $\leq$ 31; E01--E09), shown in blue, and intermediate-to-high activity (upper 67\%, SSN $>$ 31; E10--E25), shown in orange. The occurrence rate also varies substantially between encounters, with some intermediate-to-high activity encounters (e.g., E16, E19, E24, and E25) showing fewer DEs than others. This variability may reflect the different coronal structures sampled by WISPR {from which DEs might stem}, such as helmet streamers, pseudostreamers, the HCS, the S-web, and post-CME current sheets.}

{Since the heliocentric distance of PSP also decreased over this period, we compare the two activity groups with the PSP distance (panel b in Figure~\ref{fig:cycle}) to investigate LoS effects.  The rate remains $\sim$2--3 times higher at intermediate-to-high than at low activity, confirming a genuine dependence on solar activity. We fit the daily number of unique DE tracks, $N$, as a function of PSP heliocentric distance, $r$, separately for low and intermediate--high activity encounters (E01--E25). We use a single power law, $N(r) = A\,(r/r_0)^{-\alpha}$, fitted for $r \geq 20\,R_\odot$, and a broken power law fitted over the full range, $N(r) = A\,(r/r_0)^{-\alpha_1}$ for $r < r_b$ and $N(r) = A\,(r_b/r_0)^{-\alpha_1}(r/r_b)^{-\alpha_2}$ for $r \geq r_b$, where $r_0 = 20\,R_\odot$, $A$ is the rate at $r_0$ (DEs\,day$^{-1}$), $r_b$ is the break radius, and $\alpha_1$ and $\alpha_2$ are the indices inside and outside $r_b$. }

{Beyond $r_b \simeq 25$--$30\,R_\odot$, the DE occurrence rate decreases similarly in both activity groups ($\alpha_2 \simeq 2.2$--$2.7$), reflecting the fainter signal and longer LoS integration at larger PSP distances. Closer to the Sun, the rate flattens or even declines. This most likely results from observational effects, such as the shrinking Thomson sphere, which lowers the scattering efficiency, and the rapidly changing observing geometry as PSP crosses the streamer belt at high speed. Near perihelion, DEs also cross the WISPR-I FoV quickly and are therefore harder to track over the required minimum duration of 2~h, which reduces the number of detected tracks. Essentially, the ``sweet spot'' for observing DEs narrows. Extrapolated to 1~AU, the fits yield $\sim$0.14--0.57 WISPR-I DEs\,day$^{-1}$.}

A direct comparison with LASCO is complicated by differences in angular and radial FoV coverage. As a first-order correction, we assume that WISPR-I samples approximately $40^\circ$ of an approximately $200^\circ$-wide streamer belt, giving a transverse-coverage factor of $C_{\mathrm{trans}}=200^\circ/40^\circ=5$. We additionally account for the difference in radial coverage. At a representative PSP distance of $20R_\odot$, the projected radial distance is given by $b=D_{\mathrm{PSP}}\sin\epsilon$. Thus, the WISPR-I elongation range of $13.5^\circ$–$53.5^\circ$ corresponds to $b_{\mathrm{WISPR}}\approx4.7$–$16.1R_\odot$, giving $\Delta b_{\mathrm{WISPR}}\approx11.4R_\odot$. The combined LASCO C2–C3 FoV extends from approximately $1.5$ to $30R_\odot$, giving $\Delta b_{\mathrm{LASCO}}=28.5R_\odot$. The resulting radial-coverage factor is therefore $C_{\mathrm{rad}}=\Delta b_{\mathrm{LASCO}}/\Delta b_{\mathrm{WISPR}}=28.5/11.4\approx2.5$. Combining the transverse and radial corrections gives $C_{\mathrm{eff}}=C_{\mathrm{trans}}C_{\mathrm{rad}}=5\times2.5\approx12.5$, corresponding to a LASCO-equivalent occurrence rate of {$N_{\mathrm{LASCO,eq}} = 12.5 \cdot [0.14$--$0.57] \approx 2$--$7$ DEs\,day$^{-1}$. This is a lower limit, since our detection and tracking method does not capture all DEs present in the WISPR-I images.}

This value is in good agreement with the occurrence rate of {$\sim$4 blobs per day at solar minimum reported by \citet{Sheeley1997} in LASCO FoV. Additionally, the fitted relations predict that an observer at $20\,R_\odot$ would detect roughly two orders of magnitude more DEs than an observer at 1 AU, highlighting the strong dependence of the heliocentric distance of the observer on the observed occurrence rate.}

{Finally, we analyze the occurrence of the two activity groups as a function of the DE heliocentric distance at first detection, $r_2$ (Figure~\ref{fig:cycle}, panel c), fitting single and broken power laws as for the PSP distance. Most DEs are first detected at $r_2 \lesssim 10$--$12\,R_\odot$, consistent with their formation in the inner corona and subsequent outward propagation. At larger distances, first detections drop steeply ($\alpha \simeq 3.6$--$4.3$ for the single power law, $\alpha_2 \simeq 3.8$--$4.1$ beyond the break at $r_b \simeq 8$--$12\,R_\odot$), as expected from the fainter signal and stronger LoS dilution of more distant features, while inside $r_b$ the profile flattens or declines toward the Sun. As for the PSP distance, this break is mostly observational, since DEs at $r_2 \lesssim 10\,R_\odot$ enter the WISPR-I FoV only near perihelion, when the rapidly changing viewing geometry makes them harder to track. The excess of DEs during intermediate--high activity is concentrated at $r_2 \lesssim 10\,R_\odot$, where DEs are brightest, whereas at larger distances the two groups overlap because the detection limit, rather than the activity level, controls the number of observed DEs. We speculate that this excess partly consists of the smaller DEs observed during intermediate--high activity, which are detectable close to the Sun but fade faster with distance than the larger structures observed near solar minimum.}

\section{Discussion} \label{sec:discussion}

Since {2018}, PSP/WISPR has provided unprecedented high-resolution white-light observations of the near-Sun revealing a wealth of solar wind embedded DEs. These observations are found to include vortex-like blobs, Kelvin–Helmholtz instabilities, filamentary CME substructures, magnetic islands, small-scale flux ropes and reconnection-driven inflow–outflow systems within streamer and HCS regions (e.g., \citealt{Howard2022, Liewer2023,Habbal2026,Paouris2024,Ascione2024,Vourlidas2025}). In this study we create a mission-wide database statistics of DEs automatically detected {and tracked} in all available LW WISPR observations from encounters 1--25 {using a deep learning} approach.

The statistical trends identified in this work suggest that DE occurrence depends not only on solar activity, but also strongly on observing geometry (such as the WISPR fast change in FoV, distance from the Sun, variation in time of the size of its TS and LoS integration effects). {DEs latitudes differ clearly as PSP approaches the Sun and as it moves away after perihelion. This likely arises because PSP’s vantage point changes along the orbit, so the WISPR line of sight sweeps across different coronal source regions.} The broader latitude spread observed in later encounters is also consistent with the progression of the solar cycle toward more active conditions, when the coronal magnetic field becomes increasingly complex and structured leading for example to a more warped HCS and high tilt scenarios. Recent work by \citet{Paouris2025} introduced a three-dimensional visualization framework that reconstructs the HCS within the WISPR FoV, providing valuable context for interpreting the observed large-scale coronal and heliospheric structures (see Figure 2 therein). The automatically derived DE database presented in this work naturally complements this framework, as the detected DEs can be directly compared with the reconstructed three-dimensional magnetic topology. Combining the DE detections with the HCS extrapolations enables a more comprehensive investigation of the spatial relationship between DEs, the HCS, and other large-scale coronal structures, thereby improving the physical interpretation of WISPR observations.

The reconstructed DE locations are frequently found to align with large-scale heliospheric structures such as the HCS, suggesting that this region is a preferred source location for blob releases. Indeed, \cite{Wallace2025b} demonstrated that mesoscale structures observed in situ can be traced back to specific coronal magnetic topologies such as the aforementioned structures. A recent study by \cite{Carella:2025} showed through a statistical analysis of in situ measured reconnection events that the majority of these events occurred in the slow solar wind. This supports physical scenarios in which DEs are generated by intermittent magnetic reconnection or fragmentation of dense plasma structures near streamer cusps and magnetic separatrices \citep[see also][]{Reville2020ApJ, Sanchez2017ApJ, Poirier2023}. 

The results for the temporal evolution of the DE occurrence rate provides additional evidence that the automated detections capture physically meaningful variability. Minima in the derived DEs counts coincide with visually identified CMEs dominating the WISPR FoV. In several cases, renewed blob activity is observed after CME passage, including trains of DEs propagating in the wake of eruptions with delays ranging from 6 to 36 hours. These delays were determined using a peak analysis in which the local minimum in the occurrence rate within a 2-hour window around the CME time was identified and the elapsed time to the first local maximum within the subsequent 2 days was measured. \cite{Amato:2026} studied from Solar Orbiter's Metis coronagraph data properties and formation heights of blobs following a CME and derived various formation heights. Their derived speeds are in the order of 550--770 km/s, which is compared to our results the upper end of our speed distribution with maxima in the tracked DEs of 730 km/s. \cite{Patel:2025} revealed prolonged reconnection exhausts over more than 24 hours following an energetic eruption September 5, 2023. That event is related to an interaction between the CME and the nearby HCS \citep[][]{Romeo:2023}. During E13, given in Figure~\ref{fig_lat}, we actually can observe a strong change in the latitudinal DE distribution following the September 5, 2022 CME event. Assuming that DEs primarily represent the HCS location and {subsequently} the post-CME current sheet, the database provided in this study allows for a systematic investigation of CME-HCS interactions. Such interactions are expected to be more numerous during high solar activity due to the link between the HCS and complex active regions \citep{Finley:2024}. {These CME--HCS interactions} can be analyzed in detail by connecting surface structures with white-light and in situ measurements, revealing that prolonged magnetic sector transitions are closely related to CME-HCS interacting events \citep{Temmer:2026,Heinemann:2026}.

{Figure~12 suggests the presence of different families of DEs with distinct velocities, which requires further investigation. Several properties of the DEs also appear to depend on the solar cycle. During enhanced activity, higher speeds are reached closer to the Sun, and the size distribution is shallower. During enhanced activity, frequent CMEs may additionally disturb the surrounding solar wind and affect both the occurrence and the kinematics of DEs. In future work, we will also compare the properties of DEs detected in the wake of CMEs with those observed under quiescent conditions, such as their sizes and speeds, to determine whether CME-related DEs form a distinct population.}

{The DE occurrence rate is shaped by both solar activity and observing geometry. The higher rate during intermediate--high activity at the same PSP distance indicates a genuine increase in DE production with solar activity, while the common decrease with observer distance reflects the weaker signal and longer LoS integration at larger distances. The flattening close to the Sun is most likely observational, as the shrinking Thomson sphere and the rapidly changing viewing geometry near perihelion make DEs harder to track. The agreement between the extrapolated rate at 1~AU and the LASCO estimate of \citet{Sheeley1997} suggests that WISPR-I and coronagraphs at 1~AU observe the same populations of DEs, with WISPR-I resolving many more of them owing to its proximity to the Sun.}

{Finally, the activity-related excess of DEs is concentrated at small heliocentric distances, suggesting that the additional DEs form low in the corona, in agreement with \citet{Viall2015}, who found that periodic density structures form at or below $\sim$2.5\,$R_\odot$ near streamers. Composition measurements at 1~AU further indicate that these structures originate at the Sun, possibly through periodic magnetic reconnection, with the lower-frequency structures likely released by reconnection along S-web arcs, including the HCS \citep{Kepko2024JGRA}. The close association of our DEs with the HCS is consistent with this scenario, and the more complex coronal magnetic configuration at higher activity may enhance such reconnection-driven release.}

{Future work will use trajectory-fitting methods \citep[e.g.,][]{Liewer2020SoPh..295..140L} to determine the 3D positions of DEs more accurately. Indeed, the present framework assumes that all detected DEs lie on the Thomson surface. This assumption provides a baseline model for estimating the DE latitudes and sizes, since the scattered intensity is highest near the Thomson surface. Its impact on the statistical latitude analysis presented here is expected to be limited, whereas the DE longitudes are directly determined by this assumption, since the longitude depends on the position of the DE along the line of sight.} 

\section{Conclusion}

In summary, the main results and implications of this work can be outlined as follows:

\begin{itemize}
    \item {A supervised machine-learning model trained on WISPR-I LW images detects DEs with a precision of about 77\% on unseen data (test set). Applied to all WISPR-I LW observations from PSP Encounters 1--25 and combined with optical-flow tracking, it produced a catalog of 3,173 unique DE tracks (70,052 detections) with positions, sizes, and speeds, which is publicly available. The DEs have projected radial sizes from a few hundred to $\sim$3000\,Mm and a median speed of about 229\,km\,s$^{-1}$.}

    \item {The derived DE locations show good correspondence with large-scale heliospheric structures, such as the HCS and CME current sheets, consistent with an intermittent reconnection-based origin. The latitudinal distribution of DEs changes significantly between encounters and within single orbits, with broader spreads in later encounters closer to solar maximum, reflecting both the evolving solar-cycle magnetic structure and the changing viewing geometry of WISPR during perihelion.}

    \item {The DE occurrence rate broadly follows the solar cycle, increasing by about an order of magnitude from $\sim$4 DEs\,day$^{-1}$ near solar minimum (2018) to $\sim$25--45 DEs\,day$^{-1}$ near maximum (2023--2024). It also varies considerably between encounters, with some intermediate-to-high activity encounters (e.g., E16, E19, E24, and E25) showing fewer DEs. This may reflect the different coronal structures observed by WISPR, such as helmet streamers, pseudostreamers, the HCS, the S-web, and post-CME current sheets, as well as observational effects near perihelion, such as the shrinking Thomson sphere and the rapidly changing viewing geometry, which make DEs harder to track.}

    \item {At a fixed PSP heliocentric distance, intermediate-to-high activity encounters show about 2--3 times more DEs than low activity encounters, confirming a genuine solar-cycle effect. The occurrence rate decreases with the heliocentric distance of the observer following a power law, $N(r) = A\,(r/r_0)^{-\alpha}$, with $\alpha \simeq 1.4$ (low activity) and $\simeq 2.0$ (intermediate--high activity). A broken power law shows a turnover at $r_b \simeq 26$--$31\,R_\odot$: beyond it, the rate falls with similar slopes ($\alpha_2 \simeq 2.2$--$2.7$) because of the weaker signal and longer line-of-sight integration, while inside it the rate flattens or decreases because of observational effects near perihelion.}

    \item {An observer at $20\,R_\odot$ is expected to detect roughly two orders of magnitude more DEs than one at 1 AU. After correcting for the WISPR-I viewing geometry, the extrapolated rate at 1 AU corresponds to a LASCO-equivalent occurrence rate of about 2--7 DEs\,day$^{-1}$, consistent with the $\sim$4 DEs\,day$^{-1}$ reported by \citet{Sheeley1997} for streamer blobs.}

    \item {Most DEs are first detected below $r_2 \approx 10$--$12\,R_\odot$, close to the inner edge of the WISPR-I FoV. Beyond this distance, the number of first detections falls steeply as a power law ($\alpha \simeq 3.6$--$4.3$), and the two activity groups follow the same trend, with the additional DEs observed during enhanced activity appearing only at smaller distances.}

    \item {DE detections often drop while CMEs cross the WISPR-I FoV, as the CMEs obscure DEs and {may} locally disrupt the HCS. DE detections reach a minimum within ~2 h, and the rate returns to pre-CME levels after 6–36 h.}

    \item {The velocity distributions of DEs in different encounters suggest the presence of distinct families of DEs, for example slower DEs ($\sim$100--300\,km\,s$^{-1}$) dominating under quiescent conditions (e.g., E06) and faster DEs ($\gtrsim$400\,km\,s$^{-1}$, up to $\sim$600\,km\,s$^{-1}$) appearing during enhanced activity (e.g., E21), possibly associated with CME wakes. These populations, together with a comparison between DEs in CME wakes and those under quiescent conditions, will be investigated in future work.}

\end{itemize}

The methodology developed here is readily transferable to current and future heliospheric imagers. In particular, the algorithm can be retrained and adapted for data from the \textit{PUNCH} mission, which is specifically designed to investigate mesoscale solar wind structures, and for \textit{SoloHI} observations from \textit{Solar Orbiter}. Extending the model to multiple instruments would enable cross-mission DE catalogs, comparative studies across heliocentric distances, and coordinated investigations of the origin and propagation of mesoscale density structures throughout the heliosphere. {Additionally, incorporating the temporal information directly into the detection step, for example by training on image sequences rather than single frames, could further improve the identification of faint DEs and will be explored in future work.} {The publicly available catalog provides a basis for such studies and for further investigations of HCS dynamics and structured solar-wind release.}

\begin{acknowledgments}
Greta M. Cappello’s research was supported by an appointment to the
NASA Postdoctoral Program at the NASA Goddard Space Flight Center,
administered by Oak Ridge Associated Universities under contract with
NASA. This research was funded in whole or in part by the Austrian Science Fund (FWF) [10.55776/PAT2280725]. For the purpose of open access, the author has applied a CC BY public copyright license to any Author Accepted Manuscript version arising from this submission. The authors acknowledge the financial support by the University of Graz.
\end{acknowledgments}

\begin{contribution}
GMC initiated the study, performed the main part of the analysis and wrote the manuscript. MT obtained the funding, wrote parts of the manuscript and supervised the work. RJ supervised the machine learning part of the work. All authors discussed and edited the manuscript.

\end{contribution}

\appendix
\section{WISPR data products}\label{app:data_products}

The Level 2 \citep[L2;][]{Hess2021} data consist of calibrated white-light images expressed in Mean Solar Brightness (MSB) units and include contributions from both the K-corona and the F-corona. To isolate the K-corona signal and enhance transient structures, the F-corona contribution must be removed. However, due to the rapid motion of the Parker Solar Probe along its highly elliptical orbit and the significant changes in the WISPR FoV over short timescales, background subtraction techniques commonly used for observations at 1 AU are not directly applicable.

To mitigate the F-corona background, the L3 data product was developed, as described in the Appendix of \cite{Liewer2023}. This method effectively reveals large-scale K-corona structures, although it introduces a degree of blurring in the surrounding medium. An alternative approach is the LX data product \citep{Stenborg2025}, which exploits the time domain over long time intervals (more than 1 year) to model the F-corona while minimizing the influence of the variable K-corona component. This technique preserves long-lived and quasi-stationary features and is therefore well suited for studies of persistent coronal structures \citep[e.g., coronal streamers;][]{Cappello2026}. Another data product is based on the LW processing technique \citep[see also Appendix in][]{Howard2022}. The LW method enhances density structures by increasing the contrast of faint features through short-timescale background estimation, thereby facilitating their detection and tracking. In the LW approach, features that remain stationary within the instrument’s FoV are effectively removed during the background subtraction process.

\begin{figure}
    \centering
\includegraphics[width=0.7\linewidth]{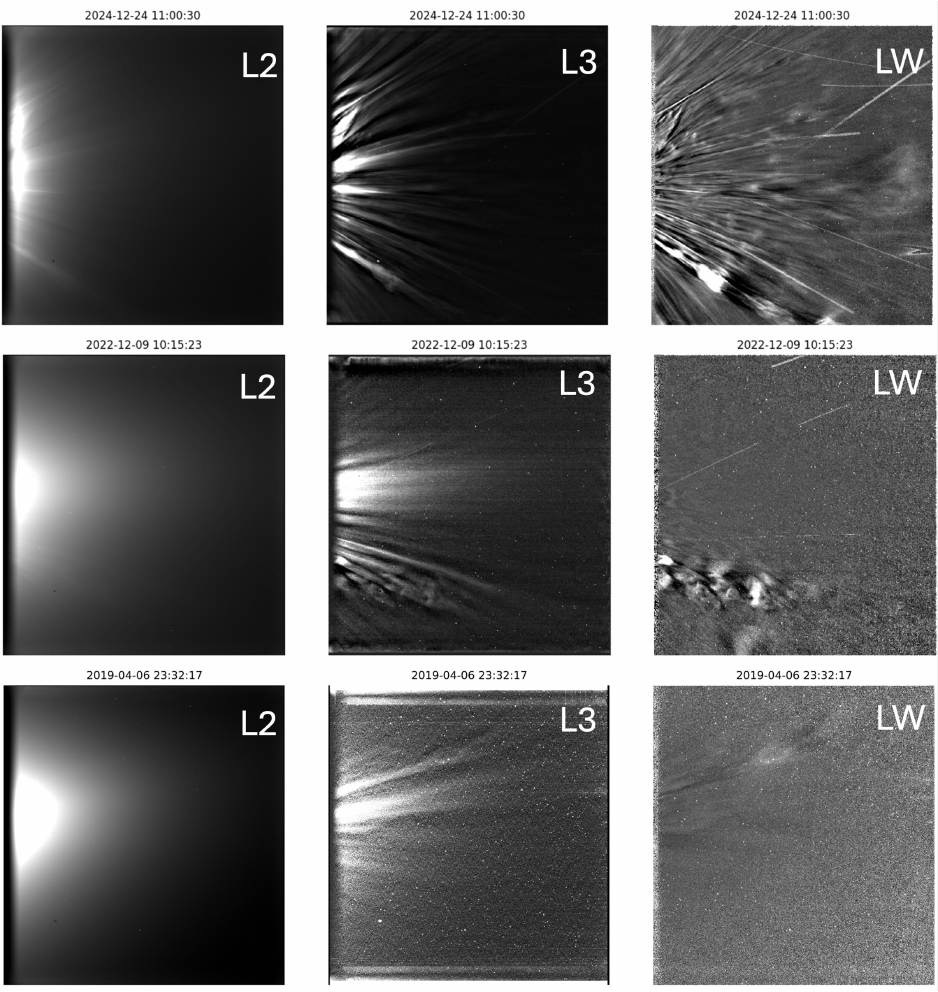}
    \caption{Comparison of the L2, L3, and LW data processing techniques for three different events observed by Parker Solar Probe WISPR. The top panel shows images acquired during the closest approach of PSP in December 2024, displaying DEs of multiple scales distributed across the FoV in latitude. The middle panel highlights a magnetic island, while the bottom panel shows post-CME current-sheet blobs. DEs appear to propagate along streamers, particularly evident in the LW processing, which removes the static streamer background and enhances small-scale transients moving along these structures.}
    \label{fig:processing}
\end{figure}

\section{Machine learning}\label{app:ML}

The model was trained with a batch size of 16 and an input resolution of \(1024 \times 1024\) pixels, chosen to preserve small-scale DE features while remaining compatible with the available GPU memory. We used the AdamW optimizer with an initial learning rate of 0.003 and a weight decay of \(5\times10^{-4}\) to limit overfitting. A cosine schedule gradually reduced the learning rate to 0.0003 by the end of training, allowing larger updates during the initial learning phase and finer adjustments at later stages.

To improve the model’s ability to recognize DEs under different observational conditions, the training images were randomly rotated by up to \(10^\circ\), horizontally flipped, translated by up to 10\%, and rescaled between approximately 0.5 and 1.5 times their original size. Mosaic augmentation, which combines four images into a single training sample, was applied with a probability of 0.7. It was disabled during the final 10 epochs so that the model could refine its predictions using images with a more realistic structure. All experiments used a fixed random seed of 42 to improve reproducibility. 

\begin{figure}
     \centering
     \includegraphics[width=1\linewidth]{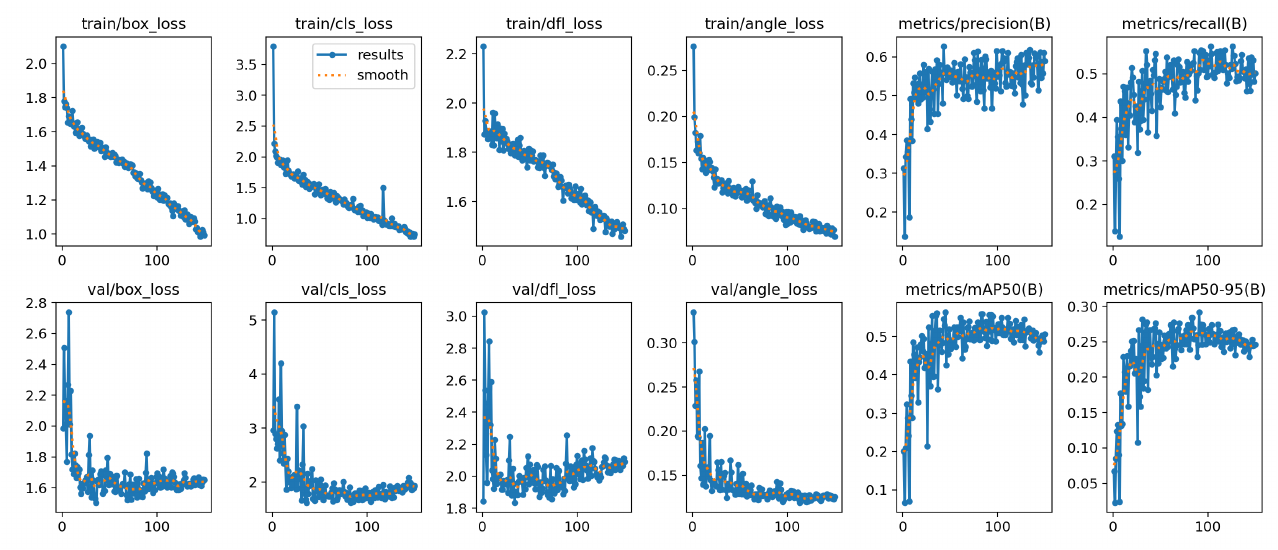}
     \caption{Evolution of the training in 150 epochs.}
     \label{fig:fig4}
 \end{figure}

Figure \ref{fig:fig4} shows the evolution of the training in 150 epochs. The learning process is stable and consistent. The loss components decrease steadily for both the training and validation sets, indicating good convergence and no signs of overfitting. At the same time, performance metrics such as precision, recall, and mAP improve throughout training, reaching higher values by the end. Altogether, these results suggest that the model achieves a good balance between accuracy and generalization, and performs reliably on unseen data. 

{As described in Section~\ref{sec:ml}, the DE detector was trained on the training and validation sets and combined with a tracking step that retains only DEs tracked for at least two hours. Here we evaluate its performance on the held-out test set, both without and with the tracking step. For the final catalog, the detector was retrained on all labeled data and paired with the same tracking step. Since this model is trained on more data, the metrics obtained on the test set can be regarded as a lower limit of its performance.}

{We compare the model detections with the manual annotation. The trained model assigns to every detection a confidence score between 0 and 1, which reflects the model's estimate of the probability that the bounding box contains a DE. Only detections with a confidence score above a chosen threshold are kept, and each is matched to an annotation if their boxes overlap sufficiently, as measured by the intersection over union (IoU). A detection that matches an annotated DE is a true positive (TP), a detection without a matching annotation is a false positive (FP), and an annotated DE that is not detected is a false negative (FN). True negatives are not defined in object detection, since the background is not counted as an object. The precision and recall are respectively $\mathrm{Precision} = \frac{\mathrm{TP}}{\mathrm{TP} + \mathrm{FP}}$ and $\mathrm{Recall} = \frac{\mathrm{TP}}{\mathrm{TP} + \mathrm{FN}}$.}

\begin{figure}
    \centering
    \includegraphics[width=\linewidth]{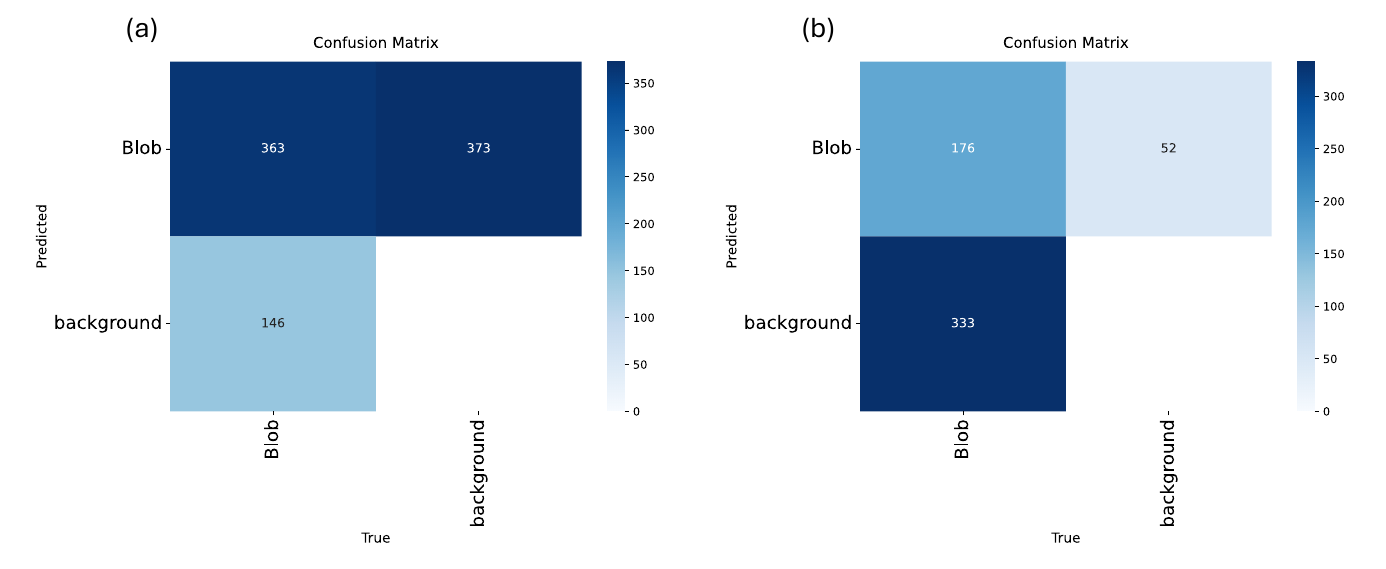}
    \caption{{Confusion matrices on the test set for (a) the DE detector alone and (b) the detector combined with the tracking step, with a confidence threshold of 0.1 and matching at IoU $\geq$ 0.1. Columns correspond to the manual annotations (ground truth) and rows to the model predictions.}}
    \label{fig:confusion}
\end{figure}

{For the catalog, we adopt a confidence threshold of 0.1 and match detections at IoU $\geq$ 0.1, which is suitable to study diffuse structures with poorly defined boundaries. With these settings (Figure~\ref{fig:confusion}, panel a), the detector alone recovers 363 of the 509 annotated DEs (TP) and misses 146 (FN), while producing 373 unmatched detections (FP), corresponding to a recall of 0.71 and a precision of 0.49.  Therefore, the single-frame detector often detects more DEs than were annotated. Some of these detections are false positives, but others correspond to faint DEs that the annotators missed.}

{Applying the tracking step and retaining only DEs tracked for at least two hours reduces the false positives from 373 to 52, increasing the precision to 0.77, while the recall decreases to 0.35, as short-lived or intermittently detected DEs are discarded (Figure~\ref{fig:confusion}, panel b). Part of this decrease arises because the annotations were made on single frames: some annotated features may not persist in time and are therefore not recovered by the tracker. Including temporal information in the annotation process will be addressed in future work. The current pipeline favors reliability over completeness while providing a sample of DEs large enough for statistical analysis. Detection examples provided as supplementary material (Section~\ref{sec:ml}) show that the full pipeline reliably identifies and follows DEs over time.}

\begin{figure*}[ht!]
\centering
\includegraphics[width=0.7\textwidth]{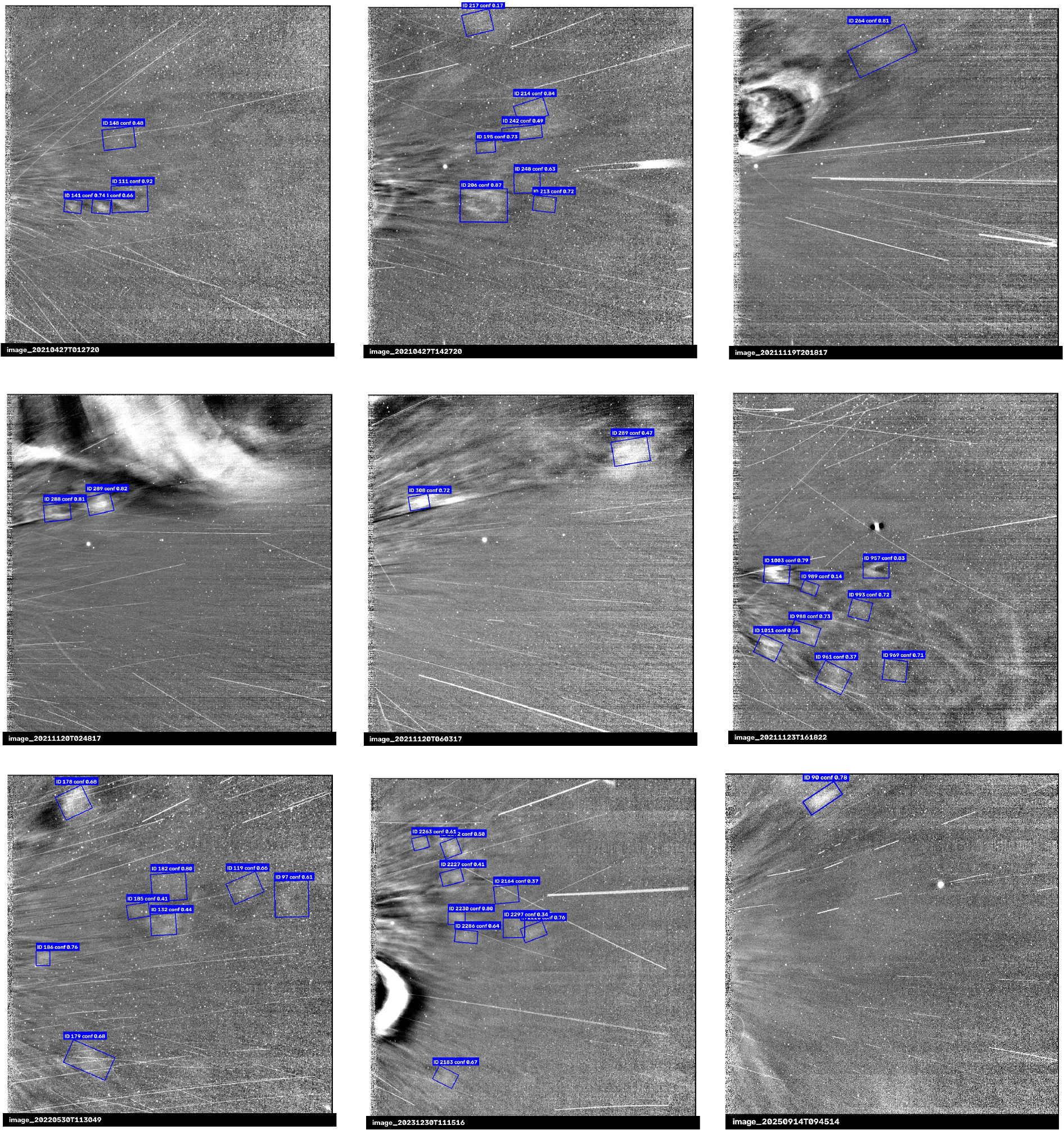}
\caption{The supervised deep learning algorithm for DE detection, as described in Section~\ref{sec:data} and Appendix~\ref{app:ML} is applied to all WISPR LW-images\footnote{\url{https://wispr.nrl.navy.mil/data/rel/fits/LW/}} available from PSP E1--E25. The resulting detections were subsequently linked using an optical flow tracking algorithm, and only blobs belonging to tracks with a minimum duration of 2 hours were retained. Example of the output of the ML detection algorithm with the bounding boxes, track ID and confidence score marked in blue. {This figure is linked to additional materials.}}
\label{fig2}
\end{figure*}

{Figure~\ref{fig2} shows examples from the final DE catalog used in Section~\ref{sec:results}, obtained with the detector retrained on all labeled data and combined with the tracking step, with the predicted boxes, track IDs, and confidence scores. The performance of this final pipeline is conservatively estimated by the test-set metrics derived above.}

\section{Statistics for each encounter}\label{app:statistics}
 
\begin{figure}
    \centering
    \includegraphics[width=1\linewidth]{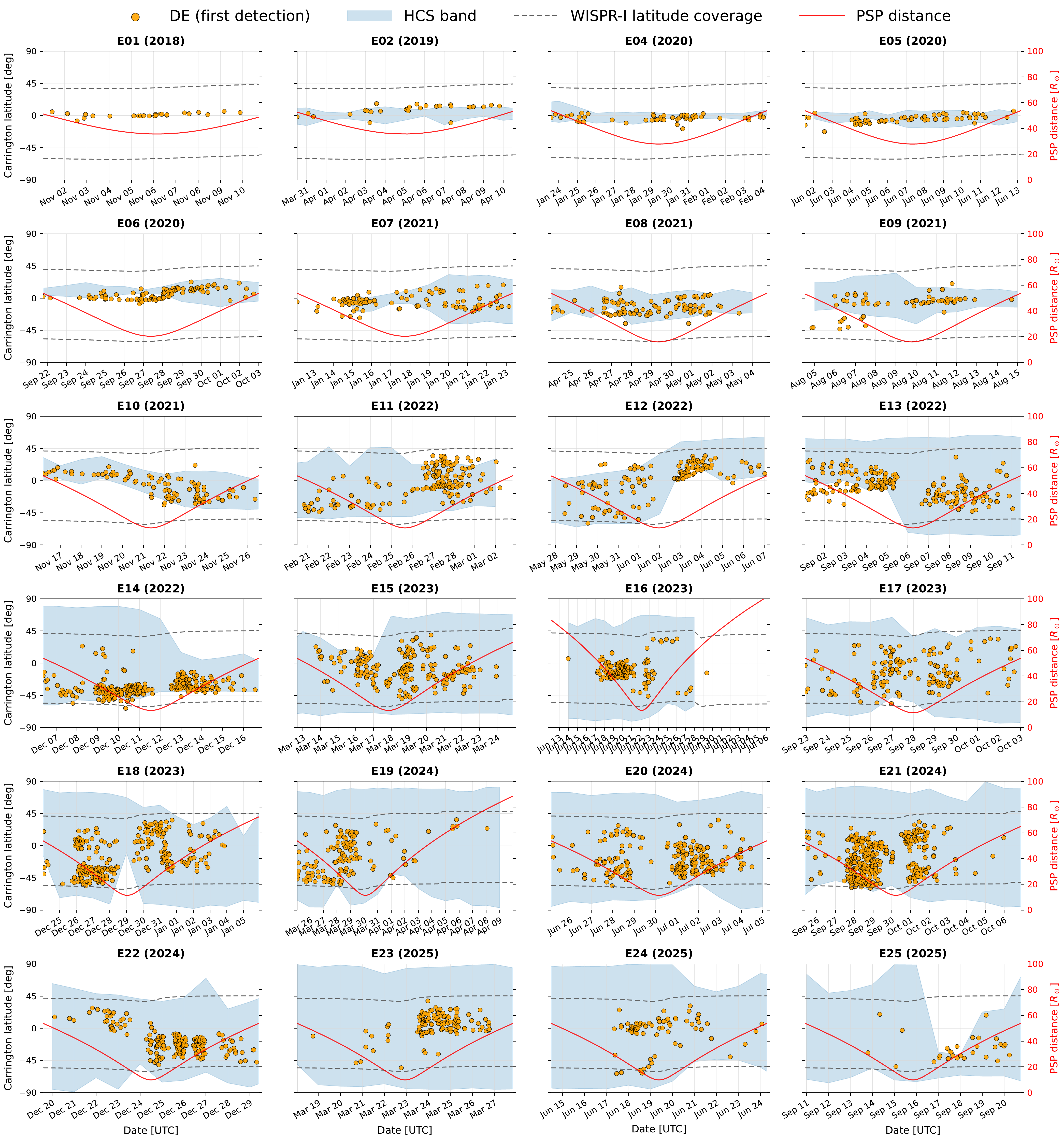}
    \caption{Same as Figure~\ref{fig_lat}, but separately shown for each encounter giving the latitudinal distribution of detected DEs over time (in orange) under the assumption of being located close to the TS. Each point represents an individual detection along a tracked DE trajectory.}
    \label{fig:statistics}
\end{figure}

Figure~\ref{fig:statistics} gives the latitudinal distribution of DEs as function of time for each encounter separately. The HCS range, as marked with a blue shaded area (see main text for details), covers for all encounters well the DE occurrence latitude.

\begin{figure}
    \centering
    \includegraphics[width=1\linewidth]{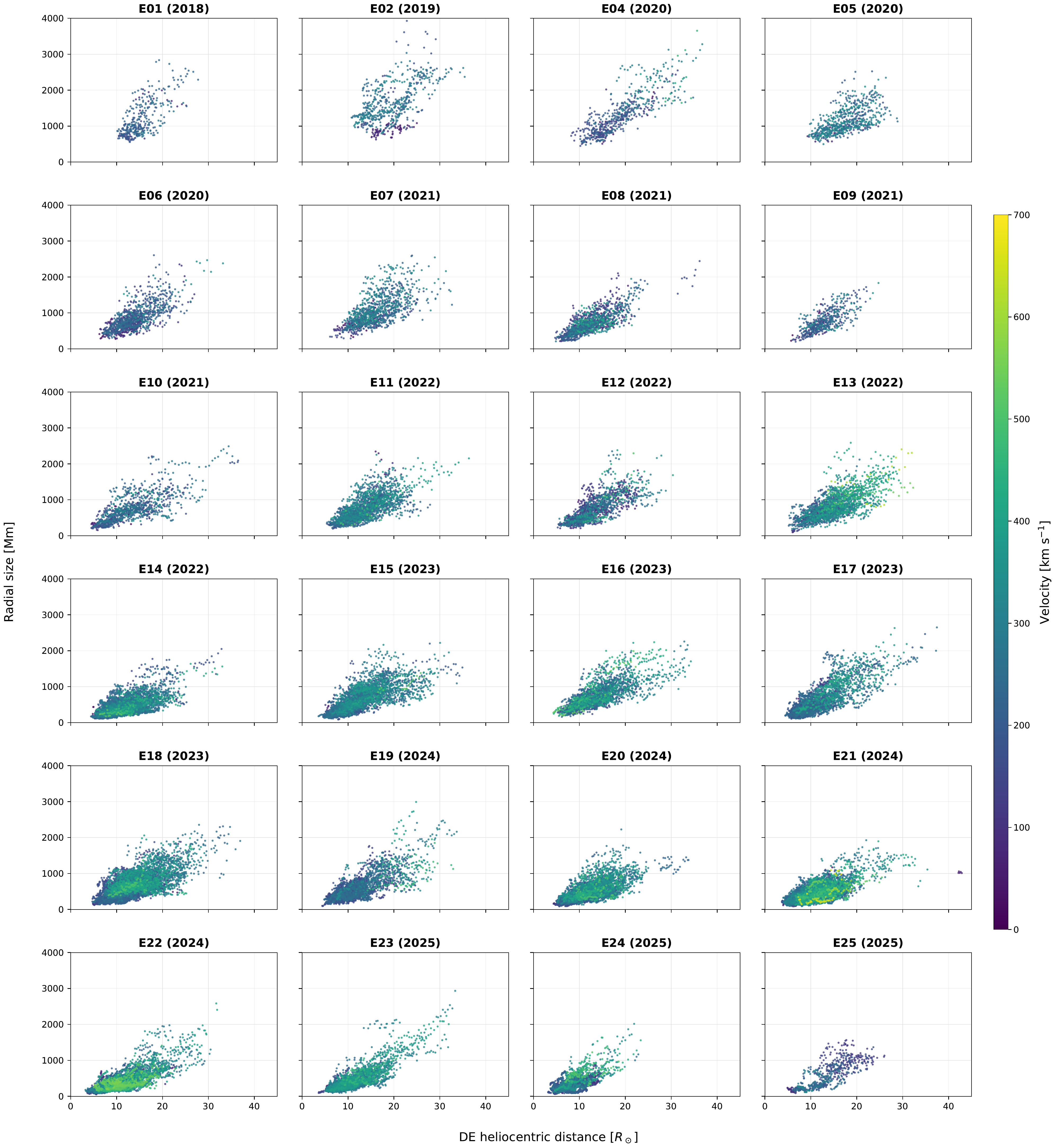}
    \caption{Projected radial size of the detected DEs as a function of heliocentric distance, shown separately for each encounter. Each point represents an individual detection along a tracked DE trajectory. A single track can therefore contribute multiple points, all colored according to the radial velocity derived from a linear fit to the complete trajectory. {In each panel, faster DEs are plotted on top of slower ones.}}
    \label{fig:velrad}
\end{figure}

Figure~\ref{fig:velrad} shows the projected radial size of the detected DEs as a function of their heliocentric distance for each PSP encounter from E01 to E25, excluding E03, for which no WISPR-I LW data are available. Each point represents an individual detection and is colored according to the projected velocity of its associated DE track. The projected radial size increases with heliocentric distance, from a few hundred megameters close to the Sun to approximately $3000$~Mm at larger distances. 

\begin{figure*}
    \centering
\includegraphics[width=\textwidth]{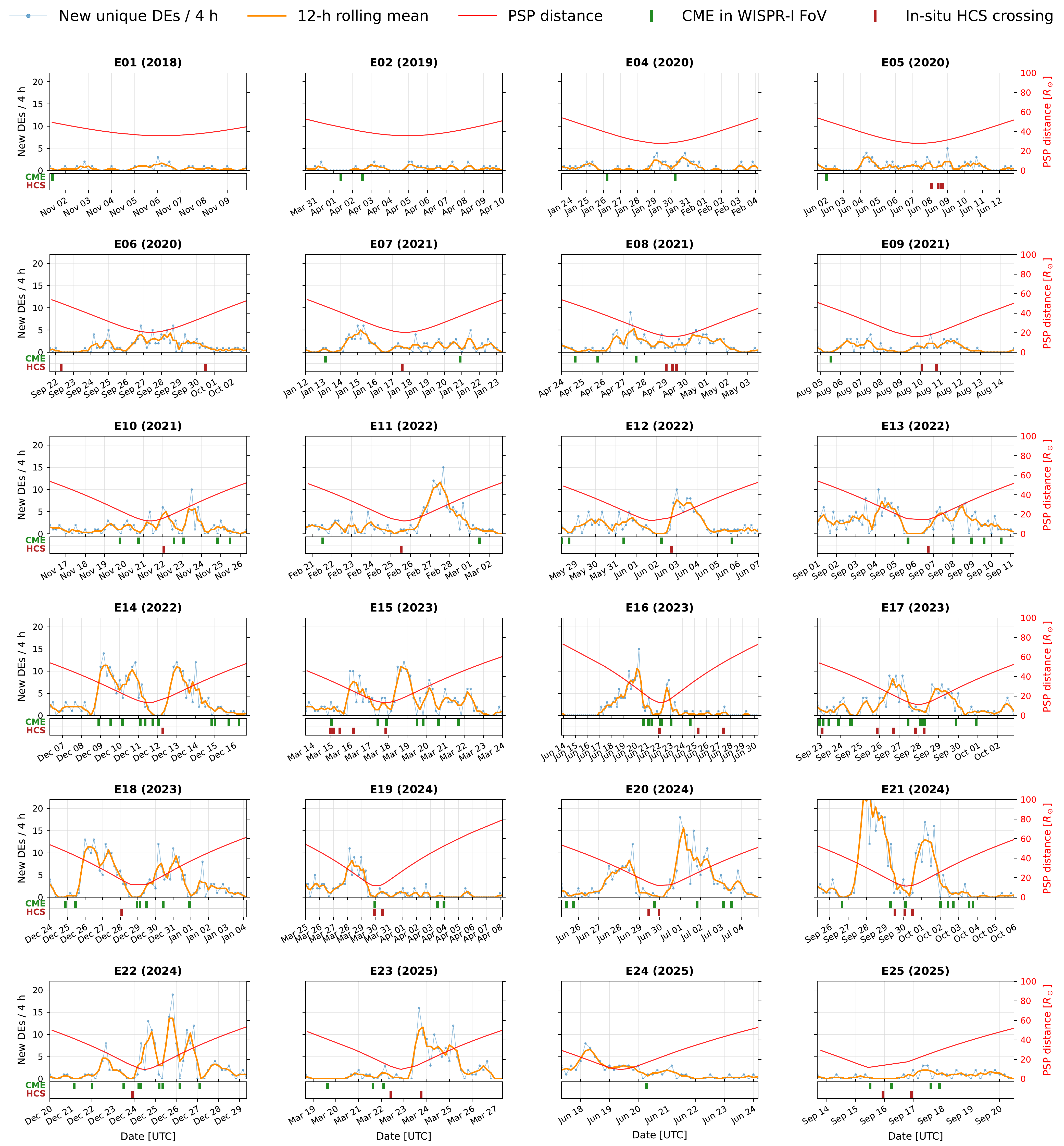}
    \caption{Same as top panel of Figure~\ref{fig_statistic} but separately shown for each encounter giving the occurrence of unique track IDs of blobs in 4-hour bin over time for encounters E1-E25. The red curve indicates the distance of PSP to the Sun in solar radii. The green dashed line is the time at which a CME appears in the FoV of WISPR, while the black dashed line is the detection of the HCS crossing in the in-situ instrument. }
    \label{fig:fit_blobs}
\end{figure*}

Figure~\ref{fig:fit_blobs} gives the number of unique track IDs of blobs per 4-hour bins, same as shown for E21 in the top panel of Figure~\ref{fig_statistic}. The red curve indicates the distance of PSP to the Sun in solar radii. {The vertical green lines give times of CME occurrences within the FoV of WISPR, while the vertical red lines mark detections of the HCS crossing from in-situ measurements.} CMEs frequently are followed by minima in the DE occurrence rate, with enhancements of DEs back to pre-CME level appearing after several hours. 

\clearpage
\bibliographystyle{aasjournalv7}

\begin{thebibliography}{}

\bibitem[Amato \emph{et al.}(2026)]{Amato:2026}Amato, E., Bemporad, A., Susino, R., Frassati, F., De Leo, Y., Bergamin, G., and, ...: 2026, {\it Astronomy and Astrophysics} {\bf 710}, A138. doi:10.1051/0004-6361/202555747.

\bibitem[Antiochos \emph{et al.}(2011)]{Antiochos2011}Antiochos, S.K., Miki{\'c}, Z., Titov, V.S., Lionello, R., and Linker, J.A.: 2011, {\it The Astrophysical Journal} {\bf 731}, 112. doi:10.1088/0004-637X/731/2/112.

\bibitem[Ascione \emph{et al.}(2024)]{Ascione2024}Ascione, M.L., Gutarra-Leon, A.J., Shaik, S.B., Linton, M.G., Battams, K., Liewer, P.C., and, ...: 2024, {\it The Astrophysical Journal} {\bf 973}, 12. doi:10.3847/1538-4357/ad5e76.

\bibitem[Brueckner \emph{et al.}(1995)]{Brueckner:1995}Brueckner, G.E., Howard, R.A., Koomen, M.J., Korendyke, C.M., Michels, D.J., Moses, J.D., and, ...: 1995, {\it Solar Physics} {\bf 162}, 357. doi:10.1007/BF00733434.

\bibitem[Cappello \emph{et al.}(2024)]{Cappello2024}Cappello, G.M., Temmer, M., Vourlidas, A., Braga, C., Liewer, P.C., Qiu, J., and, ...: 2024, {\it Astronomy and Astrophysics} {\bf 688}, A162. doi:10.1051/0004-6361/202449613.

\bibitem[Cappello \emph{et al.}(2025)]{Cappello2025}Cappello, G.M., Temmer, M., Weiler, E., Liberatore, A., M{\"o}stl, C., and Amerstorfer, T.: 2025, {\it Frontiers in Astronomy and Space Sciences} {\bf 12}, 1571024. doi:10.3389/fspas.2025.1571024.

\bibitem[Cappello \emph{et al.}(2026)]{Cappello2026}Cappello, G.M., Temmer, M., Lienhart, A., Nistic{\`o}, G., Stenborg, G., Linton, M.G., and, ...: 2026, {\it Solar Physics} {\bf 301}, 9. doi:10.1007/s11207-025-02601-1.

\bibitem[Carella \emph{et al.}(2025)]{Carella:2025}Carella, F., Lapenta, G., Bemporad, A., Eriksson, S., Innocenti, M.E., K{\"o}hne, S., and, ...: 2025, {\it Astronomy and Astrophysics} {\bf 701}, A212. doi:10.1051/0004-6361/202554265.

\bibitem[Cranmer and Winebarger(2019)]{Cranmer2019}Cranmer, S.R. and Winebarger, A.R.: 2019, {\it Annual Review of Astronomy and Astrophysics} {\bf 57}, 157. doi:10.1146/annurev-astro-091918-104416.

\bibitem[DeForest \emph{et al.}(2018)]{DeForest2018ApJ}DeForest, C.E., Howard, R.A., Velli, M., Viall, N., and Vourlidas, A.: 2018, {\it The Astrophysical Journal} {\bf 862}, 18. doi:10.3847/1538-4357/aac8e3.

\bibitem[Diercke \emph{et al.}(2024)]{Diercke2024}Diercke, A., Jarolim, R., Kuckein, C., Gonz{\'a}lez Manrique, S.J., Ziener, M., Veronig, A.M., and, ...: 2024, {\it Astronomy and Astrophysics} {\bf 686}, A213. doi:10.1051/0004-6361/202348314.

\bibitem[Domingo, Fleck, and Poland(1995)]{Domingo:1995}Domingo, V., Fleck, B., and Poland, A.I.: 1995, {\it Solar Physics} {\bf 162}, 1. doi:10.1007/BF00733425.

\bibitem[Finley(2024)]{Finley:2024}Finley, A.J.: 2024, {\it Astronomy and Astrophysics} {\bf 692}, A29. doi:10.1051/0004-6361/202451896.

\bibitem[Fox \emph{et al.}(2016)]{Fox2016}Fox, N.J., Velli, M.C., Bale, S.D., Decker, R., Driesman, A., Howard, R.A., and, ...: 2016, {\it Space Science Reviews} {\bf 204}, 7. doi:10.1007/s11214-015-0211-6.

\bibitem[Furth, Killeen, and Rosenbluth \emph{}(1963)]{Furth1963}Furth, H.P., Killeen, J., and Rosenbluth, M.N.: 1963, {\it Physics of Fluids} {\bf 6}, 459. doi:10.1063/1.1706761.

\bibitem[Gosling(1997)]{Gosling1997}Gosling, J.T.: 1997, {\it Geophysical Monograph Series} {\bf 99}, 9. doi:10.1029/GM099p0009.

\bibitem[Habbal \emph{et al.}(2026)]{Habbal2026}Habbal, S.R., Shaik, S.B., Bailey, Z., Alzate, N., Bandyopadhyay, R., Druckm{\"u}ller, M., and, ...: 2026, {\it The Astrophysical Journal} {\bf 998}, 51. doi:10.3847/1538-4357/ae2ec7.

\bibitem[Heinemann \emph{et al.}(2026)]{Heinemann:2026}Heinemann, S.G., Temmer, M., Owens, M., Kilpua, E., Farrugia, C., and, Price D.: 2026, {\it The Astrophysical Journal} {\bf in press}. doi:10.48550/arXiv.2610.28139.

\bibitem[Hess \emph{et al.}(2021)]{Hess2021}Hess, P., Howard, R.A., Stenborg, G., Linton, M., Vourlidas, A., Thernisien, A., and, ...: 2021, {\it Solar Physics} {\bf 296}, 94. doi:10.1007/s11207-021-01847-9.

\bibitem[Higginson and Lynch(2018)]{Higginson2018}Higginson, A.K. and Lynch, B.J.: 2018, {\it The Astrophysical Journal} {\bf 859}, 6. doi:10.3847/1538-4357/aabc08.

\bibitem[Howard \emph{et al.}(2008)]{Howard:2008}Howard, R.A., Moses, J.D., Vourlidas, A., Newmark, J.S., Socker, D.G., Plunkett, S.P., and, ...: 2008, {\it Space Science Reviews} {\bf 136}, 67. doi:10.1007/s11214-008-9341-4.

\bibitem[Howard \emph{et al.}(2022)]{Howard2022}Howard, R.A., Stenborg, G., Vourlidas, A., Gallagher, B.M., Linton, M.G., Hess, P., and, ...: 2022, {\it The Astrophysical Journal} {\bf 936}, 43. doi:10.3847/1538-4357/ac7ff5.

\bibitem[Kaiser \emph{et al.}(2008)]{Kaiser:2008}Kaiser, M.L., Kucera, T.A., Davila, J.M., St. Cyr, O.C., Guhathakurta, M., and Christian, E.: 2008, {\it Space Science Reviews} {\bf 136}, 5. doi:10.1007/s11214-007-9277-0.

\bibitem[\protect\citeauthoryear{Kepko \& Viall}{2019}]{Kepko2019JGRA} Kepko L., Viall N.~M., 2019, JGRA, 124, 7722. doi:10.1029/2019JA026962

\bibitem[\protect\citeauthoryear{Kurien et al.}{2024}]{Kurien2024JGRA} Kurien L.~V., Kanekal S.~G., Di Matteo S., Greeley A.~D., Schiller Q., Shumko M., Viall N.~M., et al., 2024, JGRA, 129, e2024JA032614. doi:10.1029/2024JA032614

\bibitem[Liewer \emph{et al.}(2023)]{Liewer2023}Liewer, P.C., Vourlidas, A., Stenborg, G., Howard, R.A., Qiu, J., Penteado, P., and, ...: 2023, {\it The Astrophysical Journal} {\bf 948}, 24. doi:10.3847/1538-4357/acc8c7.

\bibitem[L{\'o}pez-Portela, Miralles, and Lara(2025)]{LopezPortela2025}L{\'o}pez-Portela, C., Miralles, M.P., and Lara, A.: 2025, {\it The Astrophysical Journal} {\bf 990}, 116. doi:10.3847/1538-4357/adf4da.

\bibitem[Lynch \emph{et al.}(2025)]{Lynch2025}Lynch, B.J., Wyper, P.F., Palmerio, E., Casillas, L., Dahlin, J.T., Daldorff, L.K.S., and, ...: 2025, {\it The Astrophysical Journal Supplement Series} {\bf 277}, 40. doi:10.3847/1538-4365/adb14e.

\bibitem[Mei \emph{et al.}(2017)]{Mei:2017}Mei, Z.X., Keppens, R., Roussev, I.I., and Lin, J.: 2017, {\it Astronomy and Astrophysics} {\bf 604}, L7. doi:10.1051/0004-6361/201731146.

\bibitem[Palmerio \emph{et al.}(2024)]{Palmerio2024}Palmerio, E., Carcaboso, F., Khoo, L.Y., Salman, T.M., S{\'a}nchez-Cano, B., Lynch, B.J., and, ...: 2024, {\it The Astrophysical Journal} {\bf 963}, 108. doi:10.3847/1538-4357/ad1ab4.

\bibitem[Patel \emph{et al.}(2025)]{Patel:2025}Patel, R., Niembro, T., Xie, X., Seaton, D.B., Badman, S.T., Roy, S., and, ...: 2025, {\it Nature Astronomy} {\bf 9}, 1444. doi:10.1038/s41550-025-02623-6.

\bibitem[Paouris \emph{et al.}(2024)]{Paouris2024}Paouris, E., Stenborg, G., Linton, M.G., Vourlidas, A., Howard, R.A., and Raouafi, N.E.: 2024, {\it The Astrophysical Journal} {\bf 964}, 139. doi:10.3847/1538-4357/ad2208.

\bibitem[Paouris, Vourlidas, and Stenborg(2025)]{Paouris2025}Paouris, E., Vourlidas, A., and Stenborg, G.: 2025, {\it The Astrophysical Journal Supplement Series} {\bf 281}, 62. doi:10.3847/1538-4365/ae12ed.

\bibitem[Poirier \emph{et al.}(2023)]{Poirier2023}Poirier, N., R{\'e}ville, V., Rouillard, A.P., Kouloumvakos, A., and Valette, E.: 2023, {\it Astronomy and Astrophysics} {\bf 677}, A108. doi:10.1051/0004-6361/202347146.

\bibitem[Remeshan, Dumbovi{\'c}, and Temmer(2024)]{Remeshan2024}Remeshan, A.K., Dumbovi{\'c}, M., and Temmer, M.: 2024, {\it The Astrophysical Journal} {\bf 974}, 140. doi:10.3847/1538-4357/ad6c43.

\bibitem[R{\'e}ville \emph{et al.}(2020)]{Reville2020ApJ}R{\'e}ville, V., Velli, M., Rouillard, A.P., Lavraud, B., Tenerani, A., Shi, C., and, ...: 2020, {\it The Astrophysical Journal} {\bf 895}, L20. doi:10.3847/2041-8213/ab911d.

\bibitem[Romeo \emph{et al.}(2023)]{Romeo:2023}Romeo, O.M., Braga, C.R., Badman, S.T., Larson, D.E., Stevens, M.L., Huang, J., and, ...: 2023, {\it The Astrophysical Journal} {\bf 954}, 168. doi:10.3847/1538-4357/ace62e.

\bibitem[\protect\citeauthoryear{Sanchez-Diaz et al.}{2017}]{Sanchez2017ApJ} Sanchez-Diaz E., Rouillard A.~P., Davies J.~A., Lavraud B., Pinto R.~F., Kilpua E., 2017, ApJ, 851, 32. doi:10.3847/1538-4357/aa98e2

\bibitem[Sheeley \emph{et al.}(2009)]{Sheeley2009}Sheeley, N.R., Lee, D.D.-H., Casto, K.P., Wang, Y.-M., and Rich, N.B.: 2009, {\it The Astrophysical Journal} {\bf 694}, 1471. doi:10.1088/0004-637X/694/2/1471.

\bibitem[Sheeley and Rouillard(2010)]{SheeleyRouillard2010} Sheeley, N.R. and Rouillard, A.P.: 2010, {\it The Astrophysical Journal} {\bf 715}, 300. doi:10.1088/0004-637X/715/1/300.

\bibitem[Sheeley \emph{et al.}(1997)]{Sheeley1997}Sheeley, N.R., Wang, Y.-M., Hawley, S.H., Brueckner, G.E., Dere, K.P., Howard, R.A., and, ...: 1997, {\it The Astrophysical Journal} {\bf 484}, 472. doi:10.1086/304338.

\bibitem[Stenborg, Vourlidas, and Howard(2025)]{Stenborg2025}Stenborg, G., Vourlidas, A., and Howard, R.A.: 2025, {\it The Astrophysical Journal Supplement Series} {\bf 280}, 21. doi:10.3847/1538-4365/adf1ab.

\bibitem[Temmer \emph{et al.}(2026)]{Temmer:2026}Temmer, M., Heinemann, S.G., Dresing, N., Dumbovic, M., and Asvestari, E.: 2026, {\it The Astrophysical Journal} {\bf 1004}, 203. doi:10.3847/1538-4357/ae6dab.

\bibitem[Viall \emph{et al.}(2023)]{Viall2023}Viall, N., Borovsky, J., Higginson, A., Vourlidas, A., and Wallace, S.: 2023, {\it Bulletin of the American Astronomical Society} {\bf 55}, 416. doi:10.3847/25c2cfeb.5eda32bd.

\bibitem[Viall, Kepko, and Spence(2008)]{Viall2008}Viall, N.M., Kepko, L., and Spence, H.E.: 2008, {\it Journal of Geophysical Research (Space Physics)} {\bf 113}, A07101. doi:10.1029/2007JA012881.

\bibitem[Viall and Vourlidas(2015)]{Viall2015}Viall, N.M. and Vourlidas, A.: 2015, {\it The Astrophysical Journal} {\bf 807}, 176. doi:10.1088/0004-637X/807/2/176.

\bibitem[Vourlidas and Howard(2006)]{Vourlidas2006}Vourlidas, A. and Howard, R.A.: 2006, {\it The Astrophysical Journal} {\bf 642}, 1216. doi:10.1086/501122.

\bibitem[Vourlidas \emph{et al.}(2016)]{Vourlidas2016}Vourlidas, A., Howard, R.A., Plunkett, S.P., Korendyke, C.M., Thernisien, A.F.R., Wang, D., and, ...: 2016, {\it Space Science Reviews} {\bf 204}, 83. doi:10.1007/s11214-014-0114-y.

\bibitem[Vourlidas \emph{et al.}(2025)]{Vourlidas2025}Vourlidas, A., Paouris, E., Linton, M.G., Stenborg, G., Liewer, P.C., Riley, P., and, ...: 2025, {\it The Astrophysical Journal} {\bf 995}, L38. doi:10.3847/2041-8213/ae0d7d.

\bibitem[Verscharen, Klein, and Maruca(2019)]{Verscharen2019}Verscharen, D., Klein, K.G., and Maruca, B.A.: 2019, {\it Living Reviews in Solar Physics} {\bf 16}, 5. doi:10.1007/s41116-019-0021-0.

\bibitem[Vr{\v{s}}nak \emph{et al.}(2009)]{Vrsnak2009}Vr{\v{s}}nak, B., Poletto, G., Vuji{\'c}, E., Vourlidas, A., Ko, Y.-K., Raymond, J.C., and, ...: 2009, {\it Astronomy and Astrophysics} {\bf 499}, 905. doi:10.1051/0004-6361/200810844.

\bibitem[Liewer et al.(2024)]{Liewer2024}
Liewer, P.~C., Gallagher, B.~M., Stenborg, G., et al. 2024,
\apj, 970, 79, \doi{10.3847/1538-4357/ad509b}

\bibitem[Liewer et al.(2020)]{Liewer2020SoPh..295..140L} Liewer, P.~C., Qiu, J., Penteado, P., et al.\ 2020, \solphys, 295, 10, 140. doi:10.1007/s11207-020-01715-y

\bibitem[Liewer et al.(2025)]{Liewer2025}
Liewer, P.~C., Badman, S.~T., Linton, M., et al. 2025,
\apj, 990, 24, \doi{10.3847/1538-4357/adee13}

\bibitem[Liu et al.(2026)]{2026ApJS..285...18L}
Liu, Y., Song, H., Yan, F., \& Su, Y. 2026,
``Automatic detection of solar radio bursts using an improved 
YOLO11 model,''
\textit{The Astrophysical Journal Supplement Series},
\textbf{285}, 18,
\href{https://doi.org/10.3847/1538-4365/ae7337}
{doi:10.3847/1538-4365/ae7337}.

\bibitem[Gonidakis et al.(2026)]{2026JGRH....301023G}
Gonidakis, P., Carella, F., Dineva, E., et al. 2026,
``Comparing solar structure detection methods in SDO/AIA 
observations and the application to raw uncalibrated data,''
\textit{Journal of Geophysical Research: Machine Learning and Computation},
\textbf{3}, 01023,
\href{https://doi.org/10.1029/2025JH001023}
{doi:10.1029/2025JH001023}.

\bibitem[Seth et al.(2025)]{2025SoPh..300...89S}
Seth, P., Upendran, V., Anand, M., et al. 2025,
``SPACE-SUIT: An artificial intelligence-based chromospheric 
feature extractor and classifier for SUIT,''
\textit{Solar Physics}, \textbf{300}, 89,
\href{https://doi.org/10.1007/s11207-025-02504-1}
{doi:10.1007/s11207-025-02504-1}.

\bibitem[Kepko, Viall, and DiMatteo(2024)]{Kepko2024JGRA}Kepko, L., Viall, N.M., and DiMatteo, S.: 2024, {\it Journal of Geophysical Research (Space Physics)} {\bf 129}, e2023JA031403. doi:10.1029/2023JA031403.

\bibitem[Wallace \emph{et al.}(2025)]{Wallace2025a}Wallace, S., Higginson, A.K., Simpson, D.G., Viall, N.M., Wyper, P., and Arge, C.N.: 2025, {\it Journal of Geophysical Research (Space Physics)} {\bf 130}, e2025JA033743. doi:10.1029/2025JA03374310.22541/essoar.173724287.72753854/v1.

\bibitem[{Clette \& Lef{\`e}vre(2015)}]{SILSO_Sunspot_Number}
Clette, F., \& Lef{\`e}vre, L. 2015, SILSO Sunspot Number V2.0, WDC SILSO -- Royal Observatory of Belgium (ROB), doi:\href{https://doi.org/10.24414/qnza-ac80}{10.24414/qnza-ac80}

\bibitem[Pan \& Yang(2010)]{pan2010transfer}
Pan, S.~J., \& Yang, Q. 2010, IEEE Transactions on Knowledge and Data Engineering, 22, 1345, doi:~\href{https://doi.org/10.1109/TKDE.2009.191}{10.1109/TKDE.2009.191}

\bibitem[Wallace \emph{et al.}(2025)]{Wallace2025b}Wallace, S., Zambrana Prado, N., Gershkovich, I., Viall, N.M., Young, P., Kucera, T.A., and, ...: 2025, {\it The Astrophysical Journal} {\bf 990}, 97. doi:10.3847/1538-4357/adec6c.

\bibitem[Alzate and Di Matteo(2025)]{Alzate2025ApJ}Alzate, N. and Di Matteo, S.: 2025, {\it The Astrophysical Journal} {\bf 993}, 103. doi:10.3847/1538-4357/ae07dd.

\bibitem[Wang \emph{et al.}(1998)]{Wang1998} Wang, Y.-M., Sheeley, N.R., Walters, J.H., Brueckner, G.E., Howard, R.A., Michels, D.J., and, ...: 1998, {\it The Astrophysical Journal} {\bf 498}, L165. doi:10.1086/311321.

\bibitem[Xu and Borovsky(2015)]{Xu:2015}Xu, F. and Borovsky, J.E.: 2015, {\it Journal of Geophysical Research (Space Physics)} {\bf 120}, 70. doi:10.1002/2014JA020412.

\end{thebibliography}

\end{document}